\documentclass[letterpaper,journal]{IEEEtran}
\usepackage{amsmath,amssymb,amsfonts,amsthm}
\usepackage{graphicx,booktabs,array,multirow,cite,url}
\usepackage{microtype}
\usepackage[hidelinks,pdfauthor={Ruizhang Yang, Hao Zhu, Charalambos Konstantinou},pdftitle={Multi-Stage Data Center--Grid Co-Expansion with Interacting Decision-Dependent Uncertainties}]{hyperref}
\newtheorem{proposition}{Proposition}
\newtheorem{lemma}{Lemma}
\newtheorem{theorem}{Theorem}
\begin{document}
\bstctlcite{DDU:BSTcontrol}
\title{Multi-Stage Data Center--Grid Co-Expansion with Interacting Decision-Dependent Uncertainties}
\author{Ruizhang Yang, Hao Zhu, and Charalambos Konstantinou\vspace{-2.5em}}
\maketitle
\begin{abstract}
Expanding artificial intelligence (AI) data centers (DCs) changes both computing capacity and the disturbances the grid must accommodate. The planning value of anticipating one disturbance can therefore depend on which other risks influence investment. We develop a multi-stage robust DC--grid co-expansion framework incorporating four interacting channels of decision-dependent uncertainty (DDU). Computing expansion affects future workloads and synchronized power deviations, while renewable investment and progressive interconnection determine potential losses of renewable output and grid access. Investment-dependent affine mappings over a fixed uncertainty polytope enable separate vertex tests for feasibility and worst-case operating cost under the stated linear recourse and boundedness conditions. These results support a feasibility-aware column-and-constraint generation algorithm. We evaluate all 16 channel combinations under common physical mappings and quantify non-additivity through Shapley attribution and grouped interaction contrasts. Relative to planning with frozen exposures, full-DDU planning reduces discounted costs by 40.74\% on IEEE RTS-24 and 6.44\% on the IEEE 118-bus system. The dominant Shapley contribution shifts from renewable availability to synchronized power deviations. On the 118-bus system, jointly modeling renewable and grid-access risks raises evaluated cost by \$1.043~billion when both computing channels are frozen but saves \$279~million when both are active. These findings can help utilities and DC developers coordinate the timing and scale of infrastructure investments to accommodate growing AI workloads at lower system-wide costs.
\end{abstract}


\section{Introduction}
\label{sec:intro}

\IEEEPARstart{T}{he} rapid expansion of artificial intelligence (AI) is transforming data centers (DCs) into a major source of concentrated electricity demand. Global DC electricity consumption is projected to more than double by 2030, while the local consequences of new facilities can be disproportionately large because computing capacity can be deployed faster than generation, transmission, and interconnection infrastructure~\cite{IEA}. North American reliability assessments have similarly identified the pace of large-load interconnection and the uncertain operating behavior of emerging computational loads as growing concerns for resource adequacy and network planning~\cite{NERC}.

Distributed DCs can coordinate electricity procurement~\cite{Rao}, reshape demand~\cite{WangDemand}, participate in spatial demand response~\cite{ChenDemand}, and provide network-constrained dispatch flexibility~\cite{Tsiligkaridis}. Other studies exploit existing DC flexibility for carbon-aware computing~\cite{Hall} and privacy-preserving grid coordination~\cite{LiuPrivacy}.

Expansion models jointly choose DC sites and capacity with electricity and communication infrastructure~\cite{Vafamehr} or use data-network flexibility to defer generation and transmission investments~\cite{ChenPlanning}. Recent studies examine risk-aware distribution planning~\cite{ChenRisk}, geographically shiftable computing on transmission networks~\cite{HePlanning}, and DC energy portfolios under market uncertainty and interconnection delays~\cite{Abdelhady}.

Grid planning under uncertainty spans transmission contingencies~\cite{Mahdavi,Moreira}, robust co-expansion~\cite{DehghanExpansion}, adaptive transmission planning with linear decision rules (LDRs)~\cite{Dehghan2017AdaptiveTEP}, and large-scale decomposition~\cite{Majidi}. Stochastic planning models capture decision-dependent uncertainty (DDU) in generation and wind investment~\cite{Zhan,Yin}, including the spatial smoothing associated with wind-farm size in~\cite{Yin}. Related operating models address renewable curtailment~\cite{ChenCurtail} and flexible resources~\cite{Qi}. The form of DDU guides the solution method. In network hardening, parametric column-and-constraint generation (C\&CG) accounts for the effect of investments on which contingencies can occur~\cite{Ma2025Hardening}. For polyhedral uncertainty sets with decision-dependent right-hand sides, the Benders decomposition in~\cite{ZhangDDU} generates feasibility and optimality cuts.

In both our formulation and the three-level planning model for DCs and integrated electricity--water systems in~\cite{Liang2026Reliability}, uncertainty is realized after investment decisions and before dispatch. In that model, parametric C\&CG handles uncertainty, analytical target cascading coordinates the stakeholders, and alternating optimization updates investments. Here a single planner chooses investments on a scenario tree, with decisions shared by paths that have the same history. Each stage uses a fixed set of normalized stresses. The planner recomputes the four physical effects at each candidate plan and checks operating feasibility and cost by solving linear programs (LPs) at the vertices of the same stress set.

The robust dispatch model in~\cite{Su2020Mapping} uses scenario mapping to represent how the demand-response set point affects uncertainty. In our multi-stage expansion problem, earlier infrastructure investments determine the magnitude of future workload fluctuations, synchronized power deviations, renewable-availability losses, and grid-access reductions. An LDR specifies how operating decisions respond to observed uncertainty~\cite{Dehghan2017AdaptiveTEP}. In our formulation, the affine mappings characterize how investment decisions transform primitive uncertainty into physical loads and availability limits. We jointly optimize dispatch and computing service for each realization, allowing operating decisions to adapt to the resulting network and service constraints.

An important research gap concerns the interaction between investment-induced uncertainty and its mitigation in DC--grid co-expansion. Computing expansion can attract future workloads and increase synchronized power deviations, while grid expansion can simultaneously create uncertainty exposure and provide resources for its mitigation. These mechanisms interact through shared infrastructure and operating constraints. Consequently, the planning value of accounting for one uncertainty channel depends on which other channels are considered. Evaluating each expansion plan under its own uncertainty assumptions confounds the effect of changing the investment with the effect of changing the evaluation model. Identifying complementarity and substitution requires evaluating all plans under common physical mappings with plan-specific exposures.

To address this gap, we develop a multi-stage DC--grid co-expansion framework that jointly captures investment-induced uncertainty, risk mitigation, and their economic interactions. We make three main contributions.

1) Integrated modeling of investment-induced uncertainty and risk mitigation. We formulate a transmission-constrained, multi-stage DC--grid co-expansion model incorporating four interacting DDU channels. Building on persistent workload feedback, we link synchronized power deviations, renewable-availability exposure, and grid-access deliverability risk to computing expansion, renewable deployment, and progressive interconnection, respectively. We jointly optimize fast flexibility and network reinforcement to mitigate the resulting exposures. Commissioning schedules determine when new exposures arise and when mitigation resources become available.

2) Quantification of non-additive DDU interactions and computing-service deliverability. We develop a common-truth evaluation protocol that assesses investment policies optimized under all 16 channel combinations using the same four-channel physical mappings. We combine Shapley attribution with grouped interaction contrasts to quantify individual channel contributions and identify complementarity and substitution within and across the computing and grid sides. Investment restrictions isolate how fast flexibility limits synchronized power deviations and how network reinforcement supports local computing service.

3) Vertex-based robust co-expansion with explicit recourse-feasibility guarantees. We represent all four exposures on a fixed polytope of normalized stresses. Parametric C\&CG is used to recover contingencies compatible with hardening decisions in~\cite{Ma2025Hardening} and to handle coupled uncertainties within a decentralized planning algorithm in~\cite{Liang2026Reliability}. In our formulation, each stored stress vertex remains admissible for every plan, so direct substitution updates all four physical realizations in the master without an auxiliary scenario-selection problem. For each vertex, the physical maps are affine in the investments, which keeps the restricted master mixed-integer linear. For each plan, the maps are affine in the primitive stress. Under continuous linear recourse with fixed constraint matrices and cost coefficients, we establish separate vertex tests for operating feasibility and worst-case cost. We use the feasibility test to ensure that only robust-feasible plans enter the upper bound. We establish finite convergence under exact separation and the stated master-solution and vertex-generation conditions.

\section{Multi-Stage Data Center--Grid Co-Expansion Model}
\label{sec:coexpansion}
Computing expansion and grid energization follow separate timelines. Local service depends on computing capacity, energized access, and network capacity.

\subsection{Planning Structure and Information Tree}
Let $\mathcal B$, $\mathcal L$, and $\mathcal G$ denote the sets of buses, transmission branches, and conventional generators, respectively. Candidate data-center and renewable buses are represented by $\mathcal D,\mathcal R\subseteq\mathcal B$. The planning horizon is partitioned into stages $k\in\mathcal K$, representative operating periods $t\in\mathcal T$, and long-term scenarios $s\in\mathcal S$ with probabilities $\pi_s$. The information node reached by scenario $s$ at stage $k$ is denoted by $\nu(k,s)$. Strategic decisions are indexed by $(k,\nu)$ and are shared by scenarios occupying the same information node, so non-anticipativity is enforced by construction. Operating recourse is subsequently selected in response to the realized within-stage uncertainty.

Binary variables $z_i$ select the DC sites subject to
\begin{equation}
\sum_{i\in\mathcal D} z_i=N^{\mathrm{site}}.
\label{eq:site_count}
\end{equation}
Let $c_i^0$ denote the initial-stage computing-capacity decision and $c_{ik\nu}$ the additional capacity committed at information node $(k,\nu)$. Under computing-construction lead time $\ell^C$, the online capacity is
\begin{equation}
C_{iks}=c_i^0+\sum_{j:\,j+\ell^C\le k}c_{ij,\nu(j,s)},\qquad 0\le C_{iks}\le\bar C_i z_i.
\label{eq:compute_state}
\end{equation}
The initial-stage capacity and subsequent additions are subject to site-selection, build-rate, and horizon restrictions collected in the strategic feasible set $\mathcal X^{\mathrm{str}}$.

\subsection{Compute-to-Power Coupling and Progressive Grid Access}
Let $\eta_{iks}>0$ denote effective computing throughput per MW of IT power and $\kappa_i^{\mathrm{PUE}}$ the power usage effectiveness (PUE) of site $i$. For a local computing-service rate $y_{ikst}$, the corresponding facility demand is
\begin{equation}
P^{\mathrm{DC}}_{ikst}=\varphi_{iks}y_{ikst},\qquad \varphi_{iks}=\frac{\kappa_i^{\mathrm{PUE}}}{\eta_{iks}}.
\label{eq:compute_power}
\end{equation}
We treat workloads as divisible. Within each stage and scenario, we fix throughput per MW and PUE at each site. This aggregate conversion represents facility power at the planning time scale. Job deadlines, queueing, and load-dependent cooling would affect the service available over shorter intervals.

Computing construction and the energization of electrical interconnections are represented by separate state transitions. Let $g_i^0$ be the initial-stage energized-access decision, $g_{ik\nu}$ a new interconnection commitment, and $F^G_{i\tau s}\in[0,1]$ the fraction of that commitment energized after $\tau$ stages under long-term scenario $s$. Available energized access is
\begin{equation}
G_{iks}=g_i^0+\sum_{j=1}^{k}F^G_{i,k-j,s}g_{ij,\nu(j,s)}.
\label{eq:grid_access_state}
\end{equation}
The initial-access and new-request decisions are subject to site-selection, commissioning-rate, and capacity limits in $\mathcal X^{\mathrm{str}}$. The scenario-dependent commissioning profile describes long-term interconnection progress. It is distinct from the within-stage deliverability stress introduced in Section~\ref{sec:ddu}.

\subsection{Power-System Expansion and Network Operation}
Conventional generation, transmission, substation hosting, renewable supply, and fast-response flexibility are co-expanded with computing facilities. Let $q_{gk\nu}\ge0$ be conventional-generation additions, $u_{\ell k\nu}\in[0,1]$ and $v_{bk\nu}\in[0,1]$ normalized transmission and substation reinforcement decisions, $r_{mk\nu}\ge0$ renewable-capacity additions, and $b_{ik\nu}\ge0$ fast-response flexibility additions. Their available capacities, after the corresponding construction lead times, are denoted by $\bar P^G_{gks}$, $\bar F_{\ell ks}$, $\bar H_{bks}$, $R_{mks}$, and $B_{iks}$, respectively.

Under an uncertainty realization, let $P^G_{gkst}$ and $P^R_{mkst}$ denote conventional and renewable generation, $\theta_{bkst}$ the bus voltage angle, and $f_{\ell kst}$ the branch power flow. The data-center demand is located at buses through the corresponding incidence mapping. With native electrical load $P^N_{bkst}$ and realized synchronized computing-power deviation $S_{ikst}$, the nodal active-power balance is
\begin{equation}
\begin{aligned}
&\sum_{g\in\mathcal G_b}P^G_{gkst}+\sum_{m\in\mathcal R_b}P^R_{mkst}-P^N_{bkst}\\
&\quad-\sum_{i\in\mathcal D_b}\left(P^{\mathrm{DC}}_{ikst}+S_{ikst}\right)\\
&=\sum_{\ell\in\delta^+(b)}f_{\ell kst}-\sum_{\ell\in\delta^-(b)}f_{\ell kst}.
\end{aligned}
\label{eq:power_balance}
\end{equation}
The branch flows obey a DC power-flow approximation and available transmission ratings:
\begin{equation}
\begin{aligned}
f_{\ell kst}&=B_\ell\left(\theta_{m(\ell)kst}-\theta_{n(\ell)kst}-\phi_\ell\right),\\
|f_{\ell kst}|&\le\rho^F\bar F_{\ell ks}.
\end{aligned}
\label{eq:line_constraints}
\end{equation}
Conventional and renewable dispatch are restricted by their respective available generation capacities:
\begin{equation}
\underline P_g\le P^G_{gkst}\le\bar P^G_{gks},\qquad 0\le P^R_{mkst}\le\widetilde P^R_{mkst}.
\label{eq:generation_constraints}
\end{equation}
At each bus, native demand and facility consumption, including the synchronized deviation, must also respect the available substation/hosting capacity:
\begin{equation}
P^N_{bkst}+\sum_{i\in\mathcal D_b}\left(P^{\mathrm{DC}}_{ikst}+S_{ikst}\right)\le\rho^H\bar H_{bks}.
\label{eq:substation_constraint}
\end{equation}
If a minimum renewable-matching requirement is prescribed, it is enforced as
\begin{equation}
\sum_{m\in\mathcal R}P^R_{mkst}\ge\gamma^R\sum_{i\in\mathcal D}P^{\mathrm{DC}}_{ikst},\qquad k\ge k^R,
\label{eq:renewable_matching}
\end{equation}
where $\gamma^R=0$ makes the matching requirement inactive. At the planning timescale, linearized power flow retains the nodal active-power balances and line limits needed to identify congestion while keeping repeated dispatch evaluations across investment plans tractable~\cite{Neumann2022Capacity}. The model represents economic redispatch after the operator observes the stress. Representative periods describe the resulting operating points. Dynamic response assessment additionally requires ramp rates, activation delays, and chronological dispatch.

\subsection{Compute Recourse and Planning Objective}
Realized aggregate computing-service demand, denoted by $D_{kst}$, is balanced by local delivery $y_{ikst}$, genuine unserved computing demand $r_{kst}$, and emergency off-site/cloud computing $e_{kst}$:
\begin{equation}
\sum_{i\in\mathcal D}y_{ikst}+r_{kst}+e_{kst}=D_{kst},\quad 0\le y_{ikst}\le C_{iks}.
\label{eq:compute_balance}
\end{equation}
Both $r_{kst}$ and $e_{kst}$ are nonnegative. Off-site cloud service satisfies demand, so only $r_{kst}$ counts against the shortfall limit. With representative hours $h_t$, we impose
\begin{equation}
\sum_t h_t r_{kst}\le\epsilon^C\sum_t h_t D_{kst}.
\label{eq:sla}
\end{equation}
Let $E^{\mathrm{cl}}_{ks}$ and $E^D_{ks}$ denote total cloud purchases and computing demand, respectively. The tariff charges $c^{\mathrm{cl}}$ per unit up to $\bar\gamma^{\mathrm{cl}}E^D_{ks}$ and $c^{\mathrm{ov}}>c^{\mathrm{cl}}$ per unit thereafter. With $E^{\mathrm{ov}}_{ks}$ denoting the overflow volume, the linear formulation is
\begin{align}
E^{\mathrm{cl}}_{ks} &= \sum_t h_t e_{kst}, \quad E^D_{ks}=\sum_t h_t D_{kst}, \label{eq:cloud_energy}\\
E^{\mathrm{cl}}_{ks}-E^{\mathrm{ov}}_{ks} &\le \bar\gamma^{\mathrm{cl}}E^D_{ks}, \quad 0\le E^{\mathrm{ov}}_{ks}\le E^{\mathrm{cl}}_{ks}, \label{eq:soft_cloud}\\
C^{\mathrm{cl}}_{ks} &= c^{\mathrm{cl}}E^{\mathrm{cl}}_{ks}+(c^{\mathrm{ov}}-c^{\mathrm{cl}})E^{\mathrm{ov}}_{ks}. \label{eq:cloud_tariff}
\end{align}
The positive overflow premium ensures that cost minimization sets $E^{\mathrm{ov}}_{ks}=\max\{0,E^{\mathrm{cl}}_{ks}-\bar\gamma^{\mathrm{cl}}E^D_{ks}\}$.

Local electrical service is additionally constrained by realized grid-access availability. A nonnegative violation variable $\upsilon_{ikst}$ is permitted solely as high-penalty emergency recourse:
\begin{equation}
P^{\mathrm{DC}}_{ikst}+S_{ikst}\le\widetilde G_{iks}+\upsilon_{ikst}.
\label{eq:access_constraint}
\end{equation}
This slack relaxes the site-level access constraint but does not relax nodal balance, branch flow, or substation-hosting requirements. Native-load shedding is excluded from the baseline formulation. Thus, off-site computing procurement and access-violation penalties do not by themselves ensure feasible electrical operation for every expansion plan, motivating the explicit recourse-feasibility treatment in Section~\ref{sec:solution}.

Let $C^{\mathrm{str}}(x)$ denote the expected present value of site selection and computing, grid-access, conventional-generation, renewable, transmission, substation, and fast-flexibility investments under strategic policy $x\in\mathcal X^{\mathrm{str}}$. Let $Q_{ks}(x,\xi_{ks})$ denote the minimum representative-period-weighted operating cost at node $(k,s)$ under primitive realization $\xi_{ks}$, prior to applying the stage-level recurring-cost present-value factor. Generation, genuine computing shortfall, emergency-cloud procurement, overflow premium, and grid-access-violation penalties are included.

\section{Interacting Decision-Dependent Uncertainties}
\label{sec:ddu}
Four physical maps link investments to workload (DD), synchronized power deviations (DG), renewable availability (GG), and access deliverability (GD). The channels interact economically through shared investments and network constraints even with independent stress budgets.

\subsection{DC\texorpdfstring{$\rightarrow$}{ to }DC: Persistent Workload Feedback}
We represent the delayed response of computing demand to newly available DC capacity through a persistent workload-feedback mechanism. Let $\Delta C_{ijs}$ be the computing capacity newly available at site $i$ in stage $j$ under long-term scenario $s$. Given a maturation lag $L_D$ and a persistence parameter $\rho_D\in[0,1)$, the maturation kernel is defined by
\begin{equation}
g_D(\ell)=1-\rho_D^{\ell-L_D+1},\qquad \ell\ge L_D,
\label{eq:maturation_kernel}
\end{equation}
and the resulting mature expansion driver is
\begin{equation}
C^{\mathrm{drv}}_{iks}=\sum_{j=1}^{k-L_D}g_D(k-j)\Delta C_{ijs}.
\label{eq:mature_driver}
\end{equation}
Site-specific nonnegative coefficients $\alpha_i$ and $\beta_i$ determine, respectively, the induced mean demand and the additional demand-stress amplitude:
\begin{equation}
A^D_{ks}=\sum_i\alpha_i C^{\mathrm{drv}}_{iks},\qquad B^D_{ks}=\sum_i\beta_i C^{\mathrm{drv}}_{iks}.
\label{eq:dd_attraction}
\end{equation}
With baseline demand $D^0_{kst}$, baseline adverse-stress amplitude $\sigma^0_{kst}$, and representative-period profile $\psi_t$, realized computing demand is given by
\begin{equation}
D_{kst}=D^0_{kst}+\psi_t A^D_{ks}+\left(\sigma^0_{kst}+\psi_t B^D_{ks}\right)\xi^D_{ks}.
\label{eq:dd_demand}
\end{equation}
Each commissioned increment affects both mean demand and stress amplitude in later stages. Setting $\rho_D=0$ gives immediate maturation after the same lag. Two fleets with the same installed capacity can face different workloads because their commissioning histories differ.

\subsection{DC\texorpdfstring{$\rightarrow$}{ to }Grid: Capacity-Dependent Synchronized Power Deviations}
Synchronized computing activity can raise power draw in proportion to the installed facility-power equivalent
\begin{equation}
\bar P^{\mathrm{fac}}_{iks}=\varphi_{iks}C_{iks},
\label{eq:installed_facility_power}
\end{equation}
where $\varphi_{iks}$ is the exogenously specified conversion factor from installed computing capacity to facility power. Let $\chi_i>0$ denote the gross deviation coefficient and let $\underline\chi_i\in[0,\chi_i]$ denote the irreducible fraction. The reducible component can be mitigated through installed fast-response flexibility. A mitigation allocation $m_{iks}$ is constrained by
\begin{equation}
0\le m_{iks}\le B_{iks},\qquad m_{iks}\le(\chi_i-\underline\chi_i)\bar P^{\mathrm{fac}}_{iks},
\label{eq:fastflex_mitigation}
\end{equation}
where $B_{iks}$ denotes the available fast-flexibility capacity. The residual synchronized-deviation amplitude is
\begin{equation}
\sigma^N_{iks}=\chi_i\bar P^{\mathrm{fac}}_{iks}-m_{iks},
\label{eq:dg_amplitude}
\end{equation}
and its realized adverse power deviation is
\begin{equation}
S_{ikst}=\sigma^N_{iks}\xi^N_{iks}.
\label{eq:dg_realization}
\end{equation}
Equation~\eqref{eq:dg_realization} credits $m_{iks}\xi^N_{iks}$ MW of response against a gross deviation of $\chi_i\bar P^{\mathrm{fac}}_{iks}\xi^N_{iks}$. The bounds in~\eqref{eq:fastflex_mitigation} leave at least $\underline\chi_i\bar P^{\mathrm{fac}}_{iks}$ MW of exposure at full activation.

The capacity credit assumes that the resource can sustain the offset for the duration of the deviation. For an energy-limited resource, assigning this credit requires checking usable energy and recovery time against the event profile. The residual deviation enters the nodal, substation, and access constraints.

\subsection{Grid\texorpdfstring{$\rightarrow$}{ to }Grid: Renewable-Availability Exposure}
At capacity factor $c^R_{mt}$, online renewable capacity $R_{mks}$ supplies up to $c^R_{mt}R_{mks}$ before stress. A fixed adverse fraction $\epsilon_R\in[0,1]$ gives the potential loss
\begin{equation}
\sigma^R_{mkst}=\epsilon_R c^R_{mt}R_{mks},
\label{eq:gg_amplitude}
\end{equation}
and the corresponding realized availability bound is
\begin{equation}
\widetilde P^R_{mkst}=c^R_{mt}R_{mks}-\sigma^R_{mkst}\xi^R_{ks}.
\label{eq:gg_realization}
\end{equation}
Each additional MW of renewable capacity increases both nominal supply and the MW at risk. The value of that addition depends on where the network can deliver its output when DC power deviations occur. In particular, a low-availability realization can tighten the matching constraint~\eqref{eq:renewable_matching} at the same time that synchronized deviations consume network headroom. The planner can respond by changing the supply portfolio, the timing of the load, or its fast-response reserve.

\subsection{Grid\texorpdfstring{$\rightarrow$}{ to }DC: Interconnection Deliverability Feedback}
Energized access $G_{iks}$ creates additional exposure at rate $\gamma_i^G\ge0$ above a site-specific floor $\underline\sigma^G_{iks}\ge0$. Reinforcement provides relief $\ell^G_{iks}$ subject to
\begin{align}
0&\le\ell^G_{iks}\le\gamma_i^G G_{iks},\label{eq:gd_relief_cap}\\
\ell^G_{iks}&\le\lambda_i^H\Delta H_{iks}+\sum_{\ell\in\mathcal L}\lambda^F_{i\ell}\Delta F_{\ell ks},\label{eq:gd_relief_network}
\end{align}
where $\Delta H_{iks}$ and $\Delta F_{\ell ks}$ are, respectively, online substation and transmission-reinforcement additions. The nonnegative coefficients $\lambda_i^H$ and $\lambda^F_{i\ell}$ quantify the assumed effectiveness of these investments in mitigating deliverability exposure.

The residual deliverability-risk amplitude is
\begin{equation}
\sigma^G_{iks}=\underline\sigma^G_{iks}z_i+\gamma_i^G G_{iks}-\ell^G_{iks},
\label{eq:gd_amplitude}
\end{equation}
which gives the realized available grid access
\begin{equation}
\widetilde G_{iks}=G_{iks}-\sigma^G_{iks}\xi^G_{iks}.
\label{eq:gd_realization}
\end{equation}
The bound on relief preserves the floor at selected sites. Setting $\ell^G=0$ removes the exposure credit while retaining the physical transfer and hosting capacity of each installed asset.

\subsection{Primitive Product-Budget Set and Frozen DIU Maps}
\label{subsec:primitive_frozen}
The above physical realizations are driven by a common primitive vector
\begin{equation}
\xi_{ks}=\left(\xi^D_{ks},\xi^R_{ks},(\xi^G_{iks})_{i\in\mathcal D},(\xi^N_{iks})_{i\in\mathcal D}\right).
\label{eq:primitive_vector}
\end{equation}
Suppressing the indices $(k,s)$ in~\eqref{eq:primitive_vector}, we define the fixed product-budget uncertainty set
\begin{equation}
\mathcal U=\Bigl\{\xi\in[0,1]^{2+2|\mathcal D|}:\ \textstyle\sum_{i\in\mathcal D}\xi_i^a\le\Gamma_a,\ \forall a\in\{G,N\}\Bigr\}.
\label{eq:primitive_set}
\end{equation}
Demand and renewable stresses vary independently over $[0,1]$. The budgets $\Gamma_G$ and $\Gamma_N$ limit the aggregate activation of grid-access losses and synchronized power deviations, respectively. Investments change the physical effects of these stresses while $\mathcal U$ remains fixed. Unselected sites have zero capacity and exposure.

For the decision-independent uncertainty (DIU) benchmark, we first solve the nominal planning problem with all feedbacks active and $\xi=0$. For DD, we multiply the reference total mature capacity by the respective candidate-site averages of $\alpha_i$ and $\beta_i$ to obtain the induced mean and stress amplitude. For DG, we multiply the reference facility power averaged over selected sites by $\chi_i z_i$. For GG, current capacity determines nominal output and reference capacity determines the loss in MW. For GD, we compute a site-specific loss from reference access requests, partially pooled exposure coefficients, and reference reinforcement, subject to the site floor.

We freeze these quantities conditional on site selection. The factors $z_i$ suppress site-specific stresses at unselected sites. In each partial model, only the designated channels respond to changes in the investment plan beyond this selection effect. All physical capacity constraints remain in force.

\begin{proposition}[Separate affinity of the physical exposure maps]
\label{prop:affine}
Let $x$ collect the investments, their online states and the bounded mitigation allocations selected before the within-stage stress. For fixed profiles, conversion factors, exposure coefficients and maturation weights, the physical right-hand sides at each $(k,s)$ have the form
\begin{equation}
b(x,\xi)=b_0+Bx+\sum_j\xi_j(d_j+D_jx).
\label{eq:affine_maps}
\end{equation}
For fixed $\xi$, the right-hand sides are affine in $x$, so finitely many directions yield a mixed-integer linear programming (MILP) master under the strategic and operating constraints of Section~\ref{sec:coexpansion}. For fixed $x$, they are affine in $\xi$, the property used in Section~\ref{sec:solution} to verify feasibility and evaluate cost at vertices.
\end{proposition}
\begin{proof}
The maturation kernel is fixed, so both induced demand terms in~\eqref{eq:dd_demand} are linear in commissioned capacity. At a given $v$, synchronized stress is $v^N_i(\chi_i\varphi_{iks}C_{iks}-m_{iks})$ and renewable supply is bounded by $c^R_{mt}(1-\epsilon_R v^R)R_{mks}$. Available access is
\[
(1-\gamma_i^G v_i^G)G_{iks}-v_i^G\underline\sigma^G_{iks}z_i+v_i^G\ell^G_{iks}.
\]
All terms have the structure in~\eqref{eq:affine_maps}. The bounds on $m$ and $\ell^G$ are linear and common to the stored directions. Substitution into the dispatch constraints gives the result.
\end{proof}

The products $\xi_j D_jx$ in~\eqref{eq:affine_maps} allow the size of a loss to grow with capacity. Setting $m=\ell^G=0$ preserves both affine relationships. The allocation variables represent the saturation of mitigation. For example, the largest feasible power offset is $m=\min\{B,(\chi-\underline\chi)\bar P^{\mathrm{fac}}\}$, with indices suppressed. Retaining $m$ as a pre-stress variable keeps both limits linear in the master.

For fixed capacities, the full robust evaluation can use the largest feasible allocations. To see this, let mitigation reduce an amplitude from $a>0$ to $a'\in[0,a]$. The old amplitude produces the same loss $a'\xi_i$ at the smaller coordinate $(a'/a)\xi_i$. Zero amplitudes already give zero loss. The upper budgets in~\eqref{eq:primitive_set} allow these reductions independently. Each increase in mitigation therefore leaves the physical stress set unchanged or shrinks it. Since the allocations have no competing use or additional operating charge, using both maxima is weakly optimal. A shared mitigation resource or an equality budget would change the feasible reductions.

Once the operator observes $\xi$, dispatch and computing service are chosen by solving the operating LP. An affine rule for the full recourse vector, $w_{ks}(\xi)=w^0_{ks}+W_{ks}\xi$, would tie these choices across realizations. Here each realization can have a different set of binding constraints. For example, a constrained interconnection can shift service to the cloud, where the premium in~\eqref{eq:cloud_tariff} changes the marginal price. Section~\ref{subsec:overall_value} illustrates how reoptimization affects operating cost.

The vertex results below rely on continuous recourse with fixed constraint matrices and affine right-hand sides. Discrete job assignments, unit commitment, and nonlinear AC power flow would require a new feasibility and cost analysis.

\section{Robust Formulation and Feasibility-Aware Exact C\&CG}
\label{sec:solution}
We test operating feasibility before evaluating worst-case cost. A plan can cover all computing demand through the cloud and still fail to serve native load.

\subsection{Multi-Stage Robust Co-Expansion Problem}
Let $x\in\mathcal X^{\mathrm{str}}$ denote a non-anticipative expansion policy satisfying construction lead times and specifying mitigation and relief allocations before stress realization. At each stage--scenario pair $(k,s)$, the operator selects $w_{ks}$ after observing $\xi_{ks}\in\mathcal U$. The same stress vector governs all representative periods within each pair. Since stresses can vary independently across pairs, the worst-case operating costs are separable. The recourse value, worst-case operating cost, and optimal planning cost are
\begin{align}
Q_{ks}(x,\xi_{ks}) &= \min_{w_{ks}\in\mathcal W_{ks}(x,\xi_{ks})} c_{ks}^{\top}w_{ks}, \label{eq:recourse_value}\\
\Theta_{ks}(x) &= \sup_{\xi_{ks}\in\mathcal U} Q_{ks}(x,\xi_{ks}), \label{eq:robust_node_value}\\
Z^\star &= \min_{x\in\mathcal X^{\mathrm{str}}}\Bigl\{C^{\mathrm{str}}(x)+\sum_s\pi_s\sum_k\delta_k\Theta_{ks}(x)\Bigr\}. \label{eq:full_problem}
\end{align}
The recourse set $\mathcal W_{ks}(x,\xi_{ks})$ is defined by~\eqref{eq:compute_power} and~\eqref{eq:power_balance}--\eqref{eq:access_constraint} in Section~\ref{sec:coexpansion} under the physical mappings in Section~\ref{sec:ddu}. If $\mathcal W_{ks}(x,\xi_{ks})=\varnothing$, we set $Q_{ks}(x,\xi_{ks})=+\infty$. The probability $\pi_s$ weights scenario $s$, and $\delta_k$ discounts recurring operating costs. Variable renewable energy (VRE) dispatch may fall below available output.

\subsection{Robust Feasibility and Exact Vertex Characterization}
The robust-feasible strategic set is defined as
\begin{equation}
\begin{aligned}
\mathcal X_{\mathrm{RF}}=\big\{x\in\mathcal X^{\mathrm{str}}:\ &\mathcal W_{ks}(x,\xi)\ne\varnothing,\\
&\forall\xi\in\mathcal U,\ \forall(k,s)\big\}.
\end{aligned}
\label{eq:robust_feasible_set}
\end{equation}

\begin{lemma}[Vertex characterization of robust recourse feasibility]
\label{lem:vertex_feasibility}
For fixed $x$ and $(k,s)$, suppose that $\mathcal W_{ks}(x,\xi)$ is a continuous linear recourse system with uncertainty-independent constraint matrices and right-hand sides affine in $\xi$. If $\mathcal U$ is a nonempty compact polytope, then
\begin{equation}
\begin{aligned}
&\mathcal W_{ks}(x,\xi)\ne\varnothing,\quad \forall\xi\in\mathcal U\\
&\quad\Longleftrightarrow\quad \mathcal W_{ks}(x,v)\ne\varnothing,\quad \forall v\in\operatorname{ext}(\mathcal U).
\end{aligned}
\label{eq:vertex_feasibility}
\end{equation}
\end{lemma}
\begin{proof}
Necessity follows from $\operatorname{ext}(\mathcal U)\subseteq\mathcal U$. For sufficiency, any $\xi\in\mathcal U$ can be represented as $\xi=\sum_{j=1}^{q}\omega_jv_j$, where $v_j$ are vertices, $\omega_j\geq0$, and $\sum_j\omega_j=1$. By assumption, a feasible vector $w^j$ exists at every $v_j$. Since the recourse matrices are fixed and the uncertainty-dependent right-hand sides are affine, the vector $w=\sum_j\omega_jw^j$ satisfies the recourse equalities and inequalities at $\xi$. Hence vertex-wise feasibility implies feasibility throughout $\mathcal U$.
\end{proof}

\begin{proposition}[Worst-case operating-cost vertex sufficiency]
\label{prop:vertex}
Fix $x\in\mathcal X_{\mathrm{RF}}$ and a stage-scenario node $(k,s)$. Suppose that the operating recourse is a continuous LP with uncertainty-independent constraint matrices and objective coefficients, right-hand sides affine in $\xi$, and finite optimal value for every $\xi\in\mathcal U$. Then $Q_{ks}(x,\xi)$ is convex in $\xi$ and
\begin{equation}
\Theta_{ks}(x)=\max_{v\in\operatorname{ext}(\mathcal U)}Q_{ks}(x,v).
\label{eq:worst_vertex}
\end{equation}
\end{proposition}
\begin{proof}
For fixed $x$, the physical demand, synchronized-power deviation, renewable-availability bound, and grid-access bound are affine in the primitive realization. The feasible region of the LP dual is independent of $\xi$, and its objective is affine in $\xi$. Strong LP duality therefore represents $Q_{ks}(x,\xi)$ as the pointwise supremum of affine functions, which is convex. For any vertex decomposition $\xi=\sum_j\omega_jv_j$, convexity yields
\[
Q_{ks}(x,\xi)\leq\sum_j\omega_jQ_{ks}(x,v_j)\leq\max_j Q_{ks}(x,v_j).
\]
Since every vertex belongs to $\mathcal U$, the reverse inequality between the two maxima is immediate, proving~\eqref{eq:worst_vertex}.
\end{proof}

Lemma~\ref{lem:vertex_feasibility} detects recourse infeasibility at vertices, while Proposition~\ref{prop:vertex} gives the exact worst-case cost for feasible plans with bounded recourse costs.

For integer budgets, each site-level budget polytope has binary vertices. Two fractional entries permit opposite perturbations, and a single fractional entry leaves the budget slack. For a fixed plan, we omit the inactive coordinates of unselected sites. With $n_s$ selected sites, the number of relevant vertices is
\begin{equation}
N_V=4\left(\sum_{g=0}^{\min\{\Gamma_G,n_s\}}\binom{n_s}{g}\right)\left(\sum_{n=0}^{\min\{\Gamma_N,n_s\}}\binom{n_s}{n}\right).
\label{eq:vertex_count}
\end{equation}
 Fractional budgets or coupled primitive sets require a different vertex count. Exact separation can thus be reduced to finitely many continuous operating LPs, while its enumeration complexity remains combinatorial in the selected-site count and uncertainty budgets.

\subsection{Decision-Dependent Restricted Master Problem}
Let $\mathcal V_{ks}^{(r)}\subseteq\operatorname{ext}(\mathcal U)$ contain the vertices retained at $(k,s)$ in iteration $r$. Each vertex has a recourse vector $w_{ks}^{v}$. All vectors at the node share a cost epigraph $\theta_{ks}$. The restricted master problem (RMP) is
\begin{equation}
\begin{aligned}
\underline Z^{(r)}=\min_{x,\theta,\{w^v\}}\quad & C^{\mathrm{str}}(x)+\sum_s\pi_s\sum_k\delta_k\theta_{ks}\\
\mathrm{s.t.}\quad & x\in\mathcal X^{\mathrm{str}},\\
& w_{ks}^{v}\in\mathcal W_{ks}(x,v),\\
& \theta_{ks}\geq c_{ks}^{\top}w_{ks}^{v},\\
& v\in\mathcal V_{ks}^{(r)},\quad\forall(k,s).
\end{aligned}
\label{eq:rmp}
\end{equation}
For nonnegative operating costs we impose $\theta_{ks}\geq0$. Proposition~\ref{prop:affine} makes the RMP a MILP under the linear constraints of Section~\ref{sec:coexpansion}.

The allocations $m_{iks}$ and $\ell^G_{iks}$ are common to the recourse blocks at $(k,s)$. Only operating variables carry a superscript $v$. For the upper-bound evaluation, we may complete a candidate plan by setting its allocations to their capacity-limited maxima, as shown after Proposition~\ref{prop:affine}. In that case, $x^{(r)}$ in the evaluation denotes the completed plan.

Each block stores a normalized direction $v$. The parametric C\&CG formulation in~\cite{Ma2025Hardening} uses optimality conditions associated with a dual extreme point to recover a contingency consistent with the revised hardening plan. Substituting $v$ into~\eqref{eq:affine_maps} gives
\[
b(x,v)=\Big(b_0+\sum_jv_jd_j\Big)+\Big(B+\sum_jv_jD_j\Big)x.
\]
The constant vector and coefficient matrix remain fixed in the master, while the implied loads and availability limits change with $x$. The block enforces feasibility and the cost epigraph together. For example, a stored direction with $v^R=1$ tests a shortfall of $\epsilon_R c^R_{mt}\Delta R$ additional MW whenever the RMP adds $\Delta R$ MW at site $m$. Storing the original MW loss would miss that increment. For a site omitted during separation we extend the stored direction by zero. If a later plan selects that site, its active coordinates enter the next separation.

\subsection{Feasibility-Aware Separation and C\&CG}
\label{subsec:separation}
\emph{Feasibility separation.} Test each relevant vertex at every node. If an operating LP is infeasible, add its entire recourse block to exclude the current plan.

\emph{Worst-cost separation.} Once every relevant vertex LP has been found feasible with finite optimal value, the exact worst-case node cost is obtained from
\begin{equation}
\widehat Q_{ks}^{(r)}=\max_{v\in\operatorname{ext}(\mathcal U)}Q_{ks}(x^{(r)},v).
\label{eq:separation}
\end{equation}
A maximizing vertex $\hat v_{ks}^{(r)}$ is added when
\begin{equation}
Q_{ks}(x^{(r)},\hat v_{ks}^{(r)})>\theta_{ks}^{(r)}+\varepsilon^{\mathrm{cut}}.
\label{eq:violated_vertex}
\end{equation}

\newcounter{vertexalgorithm}
\begin{figure}[!t]
\small
\refstepcounter{vertexalgorithm}\label{alg:ccg}
\newcommand{\CCGstep}[3]{\par\noindent\hangindent=\dimexpr1.7em+#2em\relax\hangafter=1\makebox[1.7em][r]{#1.\enspace}\hspace*{#2em}#3\par}
\hrule\smallskip
\noindent\textbf{Algorithm \thevertexalgorithm} Feasibility-Aware Vertex-Based C\&CG\par
\smallskip\hrule\smallskip
\CCGstep{1}{0}{Initialize a nonempty vertex set $\mathcal V_{ks}$ for each node and set $LB\leftarrow-\infty$, $UB\leftarrow+\infty$.}
\CCGstep{2}{0}{\textbf{repeat}}
\CCGstep{3}{1.5}{Solve RMP~\eqref{eq:rmp} to obtain $\bar x^{(r)},\theta^{(r)}$, and update the valid lower bound $LB$.}
\CCGstep{4}{1.5}{Set $x^{(r)}$ to $\bar x^{(r)}$ or its completion. Evaluate operating recourse for $x^{(r)}$ at the relevant primitive vertices of each node.}
\CCGstep{5}{1.5}{\textbf{if} any recourse LP has neither a finite optimum nor a certificate of infeasibility \textbf{then}}
\CCGstep{6}{3}{Report unresolved separation and terminate without updating $UB$.}
\CCGstep{7}{1.5}{\textbf{end if}}
\CCGstep{8}{1.5}{\textbf{if} a recourse vertex is confirmed infeasible \textbf{then}}
\CCGstep{9}{3}{Add previously unstored infeasible vertices as complete recourse blocks.}
\CCGstep{10}{1.5}{\textbf{else}}
\CCGstep{11}{3}{Obtain $\widehat Q_{ks}^{(r)}$ from~\eqref{eq:separation} for all nodes.}
\CCGstep{12}{3}{Update $UB$ using~\eqref{eq:upper_bound} and retain the best robust-feasible policy.}
\CCGstep{13}{3}{Add previously unstored maximizing vertices satisfying~\eqref{eq:violated_vertex}.}
\CCGstep{14}{1.5}{\textbf{end if}}
\CCGstep{15}{0}{\textbf{until} a feasible incumbent exists and the certified gap meets tolerance}
\CCGstep{16}{0}{\textbf{Return} the best robust-feasible policy and valid bound interval.}
\smallskip\hrule
\end{figure}

For a candidate policy passing the complete vertex-feasibility test, the evaluated cost
\begin{equation}
\begin{aligned}
U(x^{(r)})&=C^{\mathrm{str}}(x^{(r)})\\
&\quad+\sum_s\pi_s\sum_k\delta_k\widehat Q_{ks}^{(r)}
\end{aligned}
\label{eq:upper_bound}
\end{equation}
is a valid upper bound on $Z^\star$. Let $UB^{(r)}$ be the smallest such certified cost obtained through iteration $r$, and let $LB^{(r)}$ be the largest valid RMP global bound recorded through that iteration. If no robust-feasible candidate has yet been certified, $UB^{(r)}=+\infty$ and the relative gap is left undefined. Otherwise, we compute the certified relative gap as
\begin{equation}
\mathrm{Gap}^{(r)}=\frac{\max\{0,UB^{(r)}-LB^{(r)}\}}{\max\{1,|UB^{(r)}|\}}.
\label{eq:gap}
\end{equation}
Only a confirmed infeasibility triggers a feasibility cut. An unresolved LP leaves the candidate uncertified. If no new block can be added and the certified gap remains above tolerance, the run is reported as unresolved. The exact result below uses zero cut tolerance.

\begin{theorem}[Finite termination and optimality guarantees]
\label{thm:finite}
Suppose that the robust co-expansion problem admits a finite optimal solution and that the conditions of Lemma~\ref{lem:vertex_feasibility} and Proposition~\ref{prop:vertex} hold. Assume that each restricted master problem is solved to global optimality, separation is exact over all relevant primitive vertices with $\varepsilon^{\mathrm{cut}}=0$, and every nonterminal iteration with a positive feasibility or optimality violation adds at least one previously unstored vertex. Then the feasibility-aware C\&CG algorithm terminates after finitely many vertex additions. For a prescribed relative optimality tolerance $\varepsilon_{\mathrm{opt}}\geq0$, termination with a certified gap not exceeding $\varepsilon_{\mathrm{opt}}$ yields a robust-feasible strategic policy with valid lower and upper bounds. In particular, when $\varepsilon_{\mathrm{opt}}=0$ and separation is exact, the algorithm returns a globally optimal robust-feasible policy.
\end{theorem}
\begin{proof}
For any $x\in\mathcal X_{\mathrm{RF}}$, choose optimal recourse at each stored vertex and set $\theta_{ks}=\Theta_{ks}(x)$. Since $Q_{ks}(x,v)\leq\Theta_{ks}(x)$ at every stored vertex, this yields a feasible solution to~\eqref{eq:rmp} with the same cost as in~\eqref{eq:full_problem}. Thus $\underline Z^{(r)}\leq Z^\star$. By Lemma~\ref{lem:vertex_feasibility}, every policy passing the complete vertex feasibility test is robust feasible. By Proposition~\ref{prop:vertex}, \eqref{eq:upper_bound} gives its exact robust cost. Taking the largest RMP optimum and the smallest certified cost through iteration $r$ gives, whenever an incumbent exists,
\begin{equation}
\underline Z^{(r)}\leq LB^{(r)}\leq Z^\star\leq UB^{(r)}.
\label{eq:bound_interval}
\end{equation}

Let $\bar x^{(r)}$ denote the RMP policy. The policy $x^{(r)}$ evaluated in~\eqref{eq:separation}--\eqref{eq:upper_bound} is either $\bar x^{(r)}$ or its completion. The RMP guarantees $Q_{ks}(\bar x^{(r)},v)\leq\theta_{ks}^{(r)}$ for every $v\in\mathcal V_{ks}^{(r)}$. Completing $m$ and $\ell^G$ within their feasible limits preserves strategic feasibility and investment cost but can change the physical realization at $v$. We therefore apply both separation tests to $x^{(r)}$.

If exact separation finds no violation, then $x^{(r)}\in\mathcal X_{\mathrm{RF}}$ and~\eqref{eq:violated_vertex} with $\varepsilon^{\mathrm{cut}}=0$ gives $\widehat Q_{ks}^{(r)}\leq\theta_{ks}^{(r)}$ at every node. Since $C^{\mathrm{str}}(x^{(r)})=C^{\mathrm{str}}(\bar x^{(r)})$ and $\pi_s\delta_k\geq0$,
\[
\begin{aligned}
UB^{(r)}&\leq U(x^{(r)})\\
&\leq C^{\mathrm{str}}(\bar x^{(r)})+\sum_s\pi_s\sum_k\delta_k\theta_{ks}^{(r)}=\underline Z^{(r)}.
\end{aligned}
\]
By~\eqref{eq:bound_interval}, $LB^{(r)}=Z^\star=UB^{(r)}$, so the algorithm stops.

Every nonterminal iteration therefore has a violation and, by hypothesis, adds at least one previously unstored node--vertex pair. Since all added pairs are retained and $\mathcal K\times\mathcal S\times\operatorname{ext}(\mathcal U)$ is finite, only finitely many such iterations are possible.

At termination, the returned policy is robust feasible and has cost $UB^{(r)}$. By~\eqref{eq:bound_interval} and the stopping test in~\eqref{eq:gap},
\[
\begin{aligned}
0\leq UB^{(r)}-Z^\star
&\leq UB^{(r)}-LB^{(r)}\\
&\leq\varepsilon_{\mathrm{opt}}\max\{1,|UB^{(r)}|\}.
\end{aligned}
\]
Thus $\varepsilon_{\mathrm{opt}}=0$ implies global optimality.
\end{proof}

\subsection{Common-Truth Evaluation and Non-Additive Channel Values}
\label{subsec:common}
We evaluate the economic consequences of recognizing individual and interacting DDU channels under a common four-channel physical uncertainty environment. Let $\mathcal N=\{DD,DG,GG,GD\}$ and let $x^S$ denote the strategic policy optimized when only the channels in $S\subseteq\mathcal N$ are made decision-dependent in the planning model. For channels outside $S$, we use the frozen maps in Section~\ref{subsec:primitive_frozen}, including the induced mean workload when DD is inactive. We fix each plan's investments, set the pre-stress mitigation and relief allocations to their feasible maxima, and reoptimize operations under all four physical maps. Let $J(S)$ denote the resulting total discounted cost. We compute the contrasts and Shapley values for plans with finite evaluation costs. The monetary value of modeling subset $S$ is defined by
\begin{equation}
V(S)=J(\varnothing)-J(S),\qquad V(\varnothing)=0.
\label{eq:value_subset}
\end{equation}
This comparison holds the evaluation model fixed as the investment plan changes. A partial model can select a policy with a higher evaluated cost than DIU, in which case $V(S)<0$.

Non-additive effects are characterized by two within-side contrasts and one between-side contrast:
\begin{equation}
\begin{aligned}
I_{\mathrm{DC}}&=V(\{DD,DG\})-V(\{DD\})-V(\{DG\}),\\
I_{\mathrm{Grid}}&=V(\{GG,GD\})-V(\{GG\})-V(\{GD\}),\\
I_{\mathrm{Cross}}&=V(\mathcal N)-V(\{DD,DG\})\\
&\quad -V(\{GG,GD\}).
\end{aligned}
\label{eq:interactions}
\end{equation}
Positive contrasts indicate complementarity and negative ones indicate overlap. Each within-group contrast measures the pairwise interaction between its two channels with the other group frozen. $I_{\mathrm{Cross}}$ captures all interactions involving channels from both groups, including three- and four-channel effects.

For the complete $2^4$ factorial comparison, the average marginal contribution of each channel $i\in\mathcal N$ is allocated using the Shapley value
\begin{equation}
\begin{aligned}
\phi_i&=\sum_{S\subseteq\mathcal N\setminus\{i\}}\frac{|S|!\,(3-|S|)!}{4!}\\
&\qquad\times\big[V(S\cup\{i\})-V(S)\big].
\end{aligned}
\label{eq:shapley}
\end{equation}
The allocations sum to $V(\mathcal N)$. We report $100\phi_i/J(\varnothing)$ in percentage points (pp) and normalize interaction contrasts by the same baseline.

\section{Case Studies}
\label{sec:case_study}
\label{sec:results}

\subsection{Test Systems and Evaluation Protocol}
\label{subsec:case_setup}

Both networks use five three-year stages, three long-term paths, two 4380-hour operating periods per year, and a 6\% annual discount rate. RTS-24 selects three of eight DC sites and IEEE 118-bus selects five of fourteen. Terminal reference peaks are 1000 and 1800~kECU, respectively. One kECU represents the throughput of 1000 reference accelerators for a given workload.

We optimize all 16 channel subsets on each network and evaluate every plan as in Section~\ref{subsec:common}. Stage quantities are probability weighted. Each path's service volumes come from a cost-maximizing vertex, so individual volumes need not be worst cases. Shortfall costs less than cloud service but is capped at 0.5\% of demand. Cloud use above 6\% incurs the overflow price. Both networks use $(\Gamma_G,\Gamma_N)=(1,2)$ and differ in topology and calibration. Table~\ref{tab:rts_main} presents eight core RTS-24 plans. These eight plans determine the three grouped contrasts in~\eqref{eq:interactions}. We use all 16 plans per network for the Shapley calculation. Section~\ref{subsec:parameters} gives the parameter settings, and Section~\ref{subsec:factorial} reports the complete $2^4$ factorial results.

\subsection{Overall Value of Modeling Interacting DDU}
\label{subsec:overall_value}

Table~\ref{tab:rts_main} reports the RTS-24 core comparisons under complete vertex-based common-truth evaluation. The frozen-DIU policy has an in-model objective of \$45.496~billion, but its cost increases to \$64.142~billion under the full-DDU truth. The resulting \$18.645~billion belief--truth gap is 29.1\% of the evaluated cost.

\begin{figure}[!tb]
\centering
\includegraphics[width=\columnwidth]{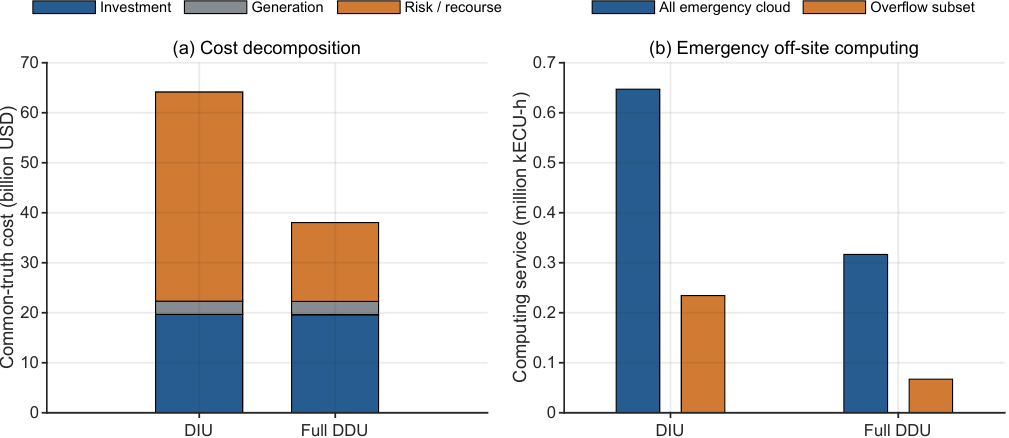}
\caption{RTS-24 DIU versus Full DDU under the common four-channel DDU truth: (a) total-cost decomposition and (b) emergency-cloud quantities.}
\label{fig:rts_cost}
\end{figure}

Full DDU achieves a common-truth cost of \$38.011~billion, a 40.74\% reduction relative to the frozen-DIU policy. Lower risk and recourse costs account for \$26.071~billion of the \$26.130~billion saving (Fig.~\ref{fig:rts_cost}). Capital expenditure changes by less than 0.5\%. To identify the relevant operating decisions, we separate the ordinary charge on all cloud purchases from the incremental overflow premium in~\eqref{eq:cloud_tariff}. Total cloud expenditure falls from \$39.646 to \$15.395~billion. Of this reduction, \$10.573~billion comes from the premium alone. Lower shortfall penalties save another \$1.820~billion.
\begin{table}[!htb]
\centering
\caption{RTS-24 performance under the full four-channel DDU model.}
\label{tab:rts_main}
\fontsize{7.6}{9.5}\selectfont
\setlength{\tabcolsep}{1.4pt}
\begin{tabular*}{\columnwidth}{@{\extracolsep{\fill}}lrrrrrrr@{}}
\toprule
Model & Cost & Saving & Penalty & Shortfall & \multicolumn{2}{c}{Cloud (\%)} & Fast flex.\\
\cmidrule(lr){6-7}
& (B\$) & (\%) & share (\%) & (\%) & Total & Overflow & (MW)\\
\midrule
DIU   & 64.142 &  0.00 & 65.20 & 0.392 & 2.422 & 0.876 &  0.00\\
DD    & 59.293 &  7.56 & 62.45 & 0.395 & 2.163 & 0.864 &  0.00\\
DG    & 53.540 & 16.53 & 58.34 & 0.140 & 1.975 & 0.718 & 25.84\\
GG    & 50.675 & 21.00 & 55.93 & 0.369 & 1.707 & 0.483 &  0.00\\
GD    & 64.200 & $-0.09$ & 65.24 & 0.392 & 2.426 & 0.876 &  0.00\\
DD+DG & 53.221 & 17.03 & 58.17 & 0.140 & 1.966 & 0.709 & 26.31\\
GG+GD & 50.733 & 20.91 & 55.99 & 0.370 & 1.711 & 0.483 &  0.00\\
Full  & 38.011 & 40.74 & 41.43 & 0.078 & 1.191 & 0.252 & 26.30\\
\bottomrule
\end{tabular*}
\end{table}

The premium is sensitive to \emph{when} demand moves off site. DIU uses cloud service for 2.422\% of demand over the horizon, well below the 6\% threshold. The tariff applies separately on each path in each stage, so the aggregate share masks expensive purchases concentrated on particular paths. Neither plan sheds native load or violates access limits. All 16 policies select buses 21, 23, and 12, isolating changes in timing, access, and resource mix at the same sites.

\emph{Operating cost along a stress direction.} Consider the Full-DDU plan on the Stage~5 high-demand path. At a worst vertex $v$, both scalar stresses and the power deviations at buses 23 and 12 are active. All access stresses are zero. As $\xi$ moves from $0$ to $v/2$ to $v$, the optimized costs $\delta_5 Q_{5,2}(x,\xi)$ are \$22.682, \$31.357, and \$45.431~billion, respectively, before path weighting.

Averaging optimal endpoint dispatches gives a feasible midpoint dispatch by Lemma~\ref{lem:vertex_feasibility}. Its cost is \$34.056~billion, so reoptimizing at the midpoint saves \$2.699~billion. An affine rule for the entire LP solution, including cloud overflow, would also interpolate the endpoint costs because the objective is linear. It therefore cannot attain all three optima. Both interpolation and reoptimization attain their largest cost on this segment at $v$.

\subsection{Standalone, Interaction, and Shapley Effects}
\label{subsec:channel_value}

For each channel, Table~\ref{tab:channel_attrib} compares the saving when that channel enters first with its average marginal contribution over all 24 orderings. The difference shows how each channel's planning value depends on the other maps.

\begin{table}[!htb]
\centering
\caption{Channel attribution from separate 16-case factorials.}
\label{tab:channel_attrib}
\begin{tabular}{lrrrr}
\toprule
 & \multicolumn{2}{c}{RTS-24} & \multicolumn{2}{c}{IEEE 118-bus}\\
\cmidrule(lr){2-3}\cmidrule(lr){4-5}
Channel & Stand. (\%) & Shap. (pp) & Stand. (\%) & Shap. (pp)\\
\midrule
DD &  7.56 &  4.05 & -0.79 & -0.08\\
DG & 16.53 & 14.36 &  5.48 &  6.24\\
GG & 21.00 & 22.34 & -0.30 & -0.08\\
GD & -0.09 & -0.01 &  1.88 &  0.36\\
\midrule
Full / sum & 40.74 & 40.74 & 6.44 & 6.44\\
\bottomrule
\end{tabular}
\end{table}

GD alone raises RTS-24 cost. With the other maps frozen, the planner reduces terminal access from 752.7 to 726.5~MW at the same 1207.3~kECU of computing capacity. Capital savings of \$8.5~million come with \$66.5~million in additional risk and recourse costs.

On RTS-24, GG contributes more on average than alone and leads the Shapley ranking at 22.34~pp. On IEEE 118-bus, DG contributes 6.24~pp of the 6.44\% saving.

\begin{table}[!htb]
\centering
\caption{Grouped DDU interactions across the two test systems (percentage points of the respective DIU common-truth cost).}
\label{tab:interaction_cross}
\begin{tabular}{lrr}
\toprule
Interaction & RTS-24 & IEEE 118-bus\\
\midrule
Within DC side ($I_{\mathrm{DC}}$) & -7.06 & +1.20\\
Within grid side ($I_{\mathrm{Grid}}$) & $\approx 0$ & -3.64\\
Cross DC--grid ($I_{\mathrm{Cross}}$) & +2.81 & +2.61\\
\bottomrule
\end{tabular}
\end{table}

Table~\ref{tab:interaction_cross} reports the grouped contrasts in~\eqref{eq:interactions}. On RTS-24, adding DD to DG saves just 0.50~pp against 7.56~pp for DD alone, yielding $-7.06$~pp of overlap. On IEEE 118-bus, the marginal saving from DD rises from $-0.79$~pp with DG frozen to $+0.40$~pp with DG active. The corresponding within-DC interaction is $+1.20$~pp using unrounded costs. Joint modeling across the two sides adds 2.81 and 2.61~pp beyond the separate group savings, respectively. On RTS-24 the overlap is visible in cloud expenditure. Adding DD to DIU cuts this expenditure by \$4.720~billion. Once DG is active, adding DD cuts it by just \$0.276~billion and leaves shortfall expenditure practically unchanged. Accounting for synchronized power risk therefore leaves less scope for workload feedback to reduce emergency costs.

\subsection{Multi-Stage Expansion and Evolving Risk Exposure}
\label{subsec:trajectory}

\begin{figure}[!tb]
\centering
\includegraphics[width=\columnwidth]{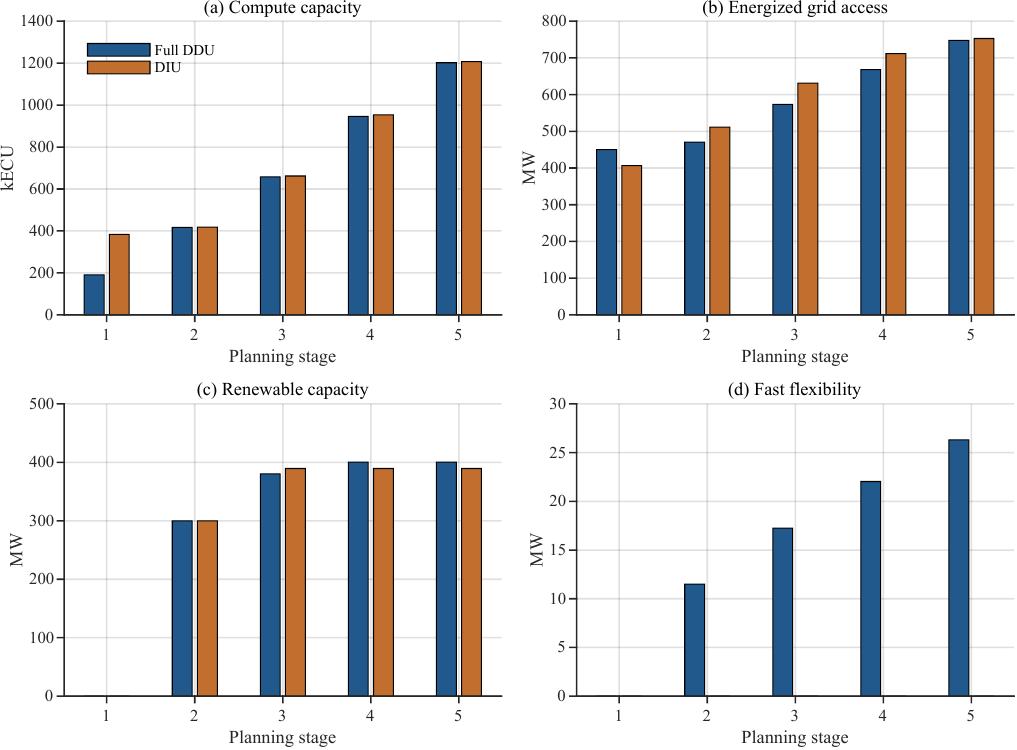}
\caption{RTS-24 stage-wise computing, energized grid-access, renewable, and fast-flexibility capacity under DIU and Full DDU.}
\label{fig:rts_trajectory}
\end{figure}

The DIU and Full-DDU plans on RTS-24 converge to within 0.5\% of each other in terminal computing capacity (Fig.~\ref{fig:rts_trajectory}). Yet Full DDU builds about half as much initial computing capacity as DIU (190.6 versus 384.1~kECU) and secures more access (450.0 versus 406.6~MW). In Stage~1 the DIU plan has more equipment but still procures 2.84\% of service from the cloud and reaches its shortfall limit. Full DDU serves the entire workload locally. In Stage~2 the two fleets already have similar installed capacities, yet the earlier buildout under DIU induces 10.02~kECU of additional peak demand versus 4.86~kECU under Full DDU. The maturation kernel propagates early investment differences into subsequent demand.

\begin{figure}[!tb]
\centering
\includegraphics[width=\columnwidth]{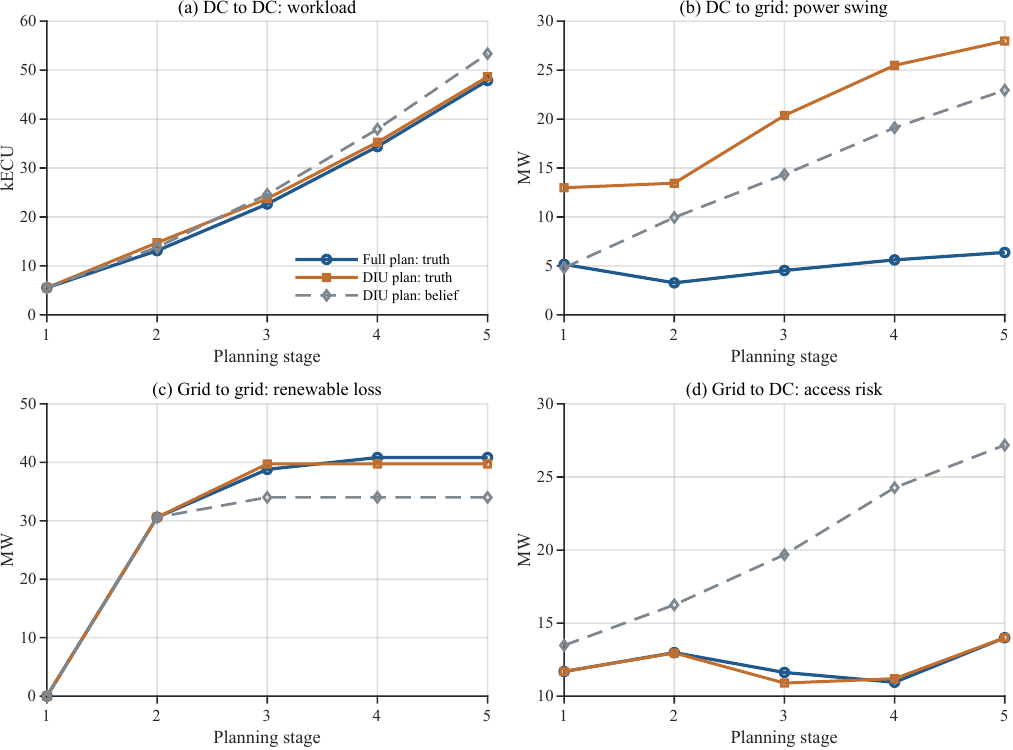}
\caption{RTS-24 stage-wise DDU exposures: Full-plan evaluation under the four-channel truth, DIU-plan evaluation under the same truth, and DIU-plan exposure under its frozen belief map.}
\label{fig:rts_exposure}
\end{figure}

Full DDU adds 11.5~MW of fast flexibility by Stage~2 and 26.3~MW by Stage~5. Relative to DIU, terminal DG exposure falls by 77\%, from 27.97 to 6.38~MW, while GG and GD exposures remain comparable (Fig.~\ref{fig:rts_exposure}). The frozen map also errs in different directions across channels. For the DIU plan it assigns 22.94~MW of terminal DG exposure versus 27.97~MW under the physical map, but assigns 27.18~MW of GD exposure versus 14.00~MW. Increasing all frozen amplitudes by a common safety factor would widen the second discrepancy.

\subsection{Fast Flexibility and Network-Reinforcement\texorpdfstring{\hfil\break}{ }Stress Tests}
\label{subsec:mitigation_adequacy}

We reoptimize Full DDU with all investments available (M0) and with new fast flexibility prohibited (M1). Removing flexibility nearly quadruples terminal DG exposure and raises cost by 14.92\% (Table~\ref{tab:fast_flex_mechanism}). Of the additional 57,356~kECU$\cdot$h of emergency service, 57,345 fall in the overflow tier. Fast response thus avoids cloud purchases precisely where their marginal price is highest.

\begin{table}[!htb]
\centering
\caption{Effects of fast-flexibility investment on RTS-24 under full DDU.}
\label{tab:fast_flex_mechanism}
\begin{tabular}{lrr}
\toprule
Metric & M0 & M1: No flex.\\
\midrule
Cost (B\$) & 38.011 & 43.682\\
Fast flexibility (MW) & 26.30 & 0.00\\
Terminal DG exposure (MW) & 6.38 & 25.34\\
Emergency cloud ($10^3$ kECU$\cdot$h) & 316.6 & 373.9\\
Overflow cloud ($10^3$ kECU$\cdot$h) & 67.1 & 124.4\\
\bottomrule
\end{tabular}
\end{table}

M2 prohibits new line and substation upgrades, restricting both capacity expansion and GD relief. M3 also prohibits new fast flexibility. Both retain existing infrastructure. We measure the terminal capacity gap and local computing-service coverage (LCSC) by
\begin{align}
G^{\mathrm{loc}}_m &= \max\{0,C^{\mathrm{Full},M0}_{5}-C^{\mathrm{Full},m}_{5}\},\\
\mathrm{LCSC}_m &=100\left(1-\frac{E^{\mathrm{cloud}}_m+E^{\mathrm{short}}_m}{E^{\mathrm{demand}}_m}\right)\%.
\label{eq:local_compute_adequacy}
\end{align}
Here $C_5$ is terminal computing capacity and $E$ denotes weighted service volumes for the indicated plan.

\begin{table}[!htb]
\centering
\caption{RTS-24 computing-service adequacy under reinforcement and flexibility restrictions.}
\label{tab:mitigation_adequacy}
\begin{tabular}{lrrrrr}
\toprule
Case & Capacity & Gap & LCSC & Cloud & Shortfall\\
 & (kECU) & (kECU) & (\%) & (\%) & (\%)\\
\midrule
M0: All       &1201.73&0.00&98.73&1.19&0.078\\
M1: No flex   &1201.11&0.63&98.51&1.41&0.078\\
M2: No reinf. &287.28&914.46&39.45&60.08&0.472\\
M3: Neither   &286.96&914.78&38.48&61.05&0.472\\
\bottomrule
\end{tabular}
\end{table}

\begin{figure}[!tb]
\centering
\includegraphics[width=\columnwidth]{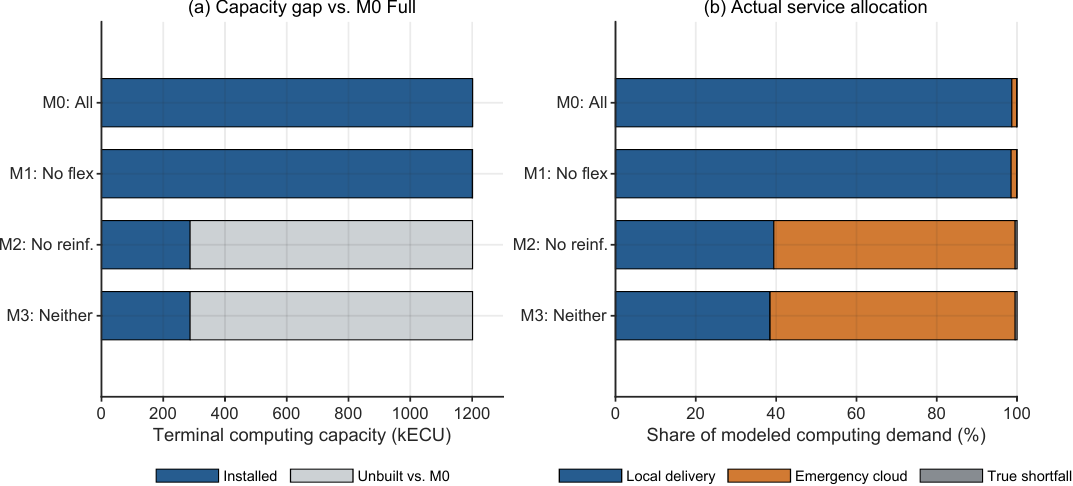}
\caption{Effects of restricting new grid reinforcement on (a) terminal installed computing capacity and its reduction relative to M0, and (b) local computing-service coverage, emergency-cloud procurement, and genuine computing shortfall.}
\label{fig:local_compute_stress}
\end{figure}

By Stage~5, M0 and M1 add 549.2 and 564.8~MW of substation capacity, respectively, with no line additions. These upgrades expand local hosting capacity and reduce GD exposure through~\eqref{eq:gd_relief_network}. M1 retains nearly all of M0's computing capacity at higher operating cost. Without reinforcement, terminal computing capacity falls by about 76\% relative to M0. Both M2 and M3 meet the shortfall limit by sourcing over 60\% of demand from the cloud (Table~\ref{tab:mitigation_adequacy} and Fig.~\ref{fig:local_compute_stress}). Even with fast flexibility available, M2 serves less than 40\% of demand locally because~\eqref{eq:fastflex_mitigation} limits the power offset to the reducible deviation. Sustaining the underlying facility load still requires sufficient hosting capacity.

\subsection{Value of Multi-Stage Adaptivity and\texorpdfstring{\hfil\break}{ }Temporal Persistence}
\label{subsec:temporal_value}

\begin{table}[!htb]
\centering
\caption{RTS-24 effects of adaptation and temporally persistent DDU. Premiums are relative to adaptive Full DDU.}
\label{tab:temporal}
\begin{tabular}{lrrrr}
\toprule
Policy & Cost & Premium & Capex & Fast flex.\\
 & (B\$) & (\%) & (B\$) & (MW)\\
\midrule
Adaptive Full & 38.011 & 0.00 & 19.587 & 26.30\\
Static Full & 40.114 & 5.53 & 21.744 & 32.84\\
Full, $\rho_D=0$ & 38.544 & 1.40 & 19.927 & 26.38\\
Adaptive DIU & 64.142 & 68.74 & 19.677 & 0.00\\
\bottomrule
\end{tabular}
\end{table}

Fixing the expansion path before observing the long-term scenario raises cost by 5.53\% (Table~\ref{tab:temporal}). Extra capital commitments of \$2.157~billion slightly exceed the total premium. Preserving adaptivity but assuming immediate maturation after the lag ($\rho_D=0$) raises cost by 1.40\% under persistent feedback.

\subsection{IEEE 118-Bus Validation and\texorpdfstring{\hfil\break}{ }Resource Reconfiguration}
\label{subsec:ieee118}

Table~\ref{tab:ieee118_factorial16} compares all 16 IEEE 118-bus policies by pairing each combination of DD, DG, and GG with GD frozen and active. The DIU cost rises from \$48.628~billion under its own mapping to \$50.714~billion under common truth. Full DDU achieves the lowest evaluated cost, saving 6.44\% relative to DIU.

\begin{table}[!htb]
\centering
\caption{IEEE 118-bus factorial results under the common four-channel DDU model.}
\label{tab:ieee118_factorial16}
\footnotesize
\setlength{\tabcolsep}{2pt}
\begin{tabular*}{\columnwidth}{@{\extracolsep{\fill}}lrrrr@{}}
\toprule
\multirow{2}{*}{Other channels} & \multicolumn{2}{c}{GD frozen} & \multicolumn{2}{c@{}}{GD active}\\
\cmidrule(lr){2-3}\cmidrule(l){4-5}
& Cost (B\$) & Saving (\%) & Cost (B\$) & Saving (\%)\\
\midrule
None     & 50.714 & $+0.00$ & 49.760 & $+1.88$\\
DD       & 51.116 & $-0.79$ & 51.132 & $-0.82$\\
DG       & 47.932 & $+5.48$ & 47.896 & $+5.55$\\
DD+DG    & 47.727 & $+5.89$ & 47.693 & $+5.96$\\
GG       & 50.865 & $-0.30$ & 51.757 & $-2.06$\\
DD+GG    & 50.902 & $-0.37$ & 50.863 & $-0.30$\\
DG+GG    & 47.687 & $+5.97$ & 47.652 & $+6.04$\\
DD+DG+GG & 47.481 & $+6.37$ & 47.448 & $+6.44$\\
\bottomrule
\end{tabular*}
\end{table}

\begin{table}[!htb]
\centering
\caption{Cross-system economic and infrastructure comparison under the common four-channel DDU truth.}
\label{tab:cross_system}
\begin{tabular}{@{}lrrrr@{}}
\toprule
 & \multicolumn{2}{c}{RTS-24} & \multicolumn{2}{c}{IEEE 118-bus}\\
\cmidrule(lr){2-3}\cmidrule(lr){4-5}
Metric & DIU & Full & DIU & Full\\
\midrule
Common-truth total cost (B\$) & 64.142 & 38.011 & 50.714 & 47.448\\
Strategic investment (B\$) & 19.677 & 19.587 & 36.478 & 34.647\\
Generation operating cost (B\$) & 2.647 & 2.677 & 11.590 & 12.800\\
Risk and recourse cost (B\$) & 41.818 & 15.747 & 2.646 & 0.0016\\
Risk and recourse share (\%) & 65.20 & 41.43 & 5.22 & 0.0033\\
Terminal VRE capacity (MW) & 389.55 & 400.29 & 3520.00 & 947.35\\
Terminal fast flexibility (MW) & 0.00 & 26.30 & 0.00 & 46.95\\
\bottomrule
\end{tabular}
\end{table}

\begin{figure}[!tb]
\centering
\includegraphics[width=\columnwidth]{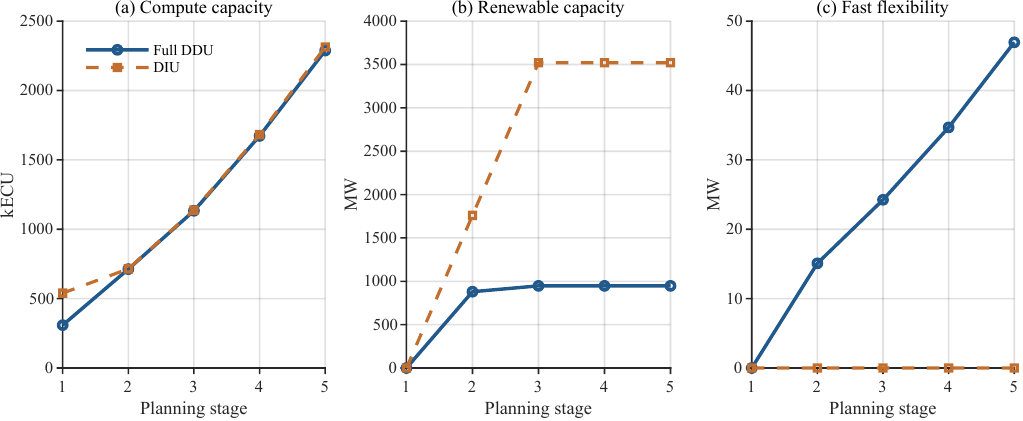}
\caption{IEEE 118-bus resource reconfiguration under Full DDU and DIU.}
\label{fig:118_resources}
\end{figure}

Relative to DIU, Full DDU cuts investment by \$1.831~billion and risk and recourse costs by \$2.644~billion, offsetting a \$1.210~billion rise in generation costs (Table~\ref{tab:cross_system}). Despite its smaller initial fleet, Full DDU approaches DIU's terminal computing capacity (Fig.~\ref{fig:118_resources}) and reduces terminal DG exposure from 27.71 to 6.99~MW. Both Full DDU and GG alone reduce terminal VRE capacity from 3520 to about 947~MW. With GG alone, the \$1.496~billion investment saving falls short of the additional \$1.254~billion in generation costs and \$0.394~billion in risk and recourse costs. The economic benefit of renewable reconfiguration therefore depends on how the planner manages synchronized power deviations.

The within-group interactions have opposite signs (Table~\ref{tab:interaction_cross}). DD alone saves \$128~million in investment but adds \$538~million in risk and recourse costs, mainly from shortfalls. With DG active, adding DD saves \$207~million in investment and changes risk and recourse costs by less than \$1~million. Total cost falls from \$47.932 to \$47.727~billion. This reversal in the marginal value of DD yields a within-DC interaction of $+1.20$~pp. On the grid side, GD alone saves 1.88\%, but adding GD to GG raises cost from \$50.865 to \$51.757~billion as a \$923~million increase in risk and recourse costs outweighs a small investment saving. The resulting grid-side interaction is $-3.64$~pp.

The $+2.61$~pp cross-group interaction reflects a reversal in the value of jointly modeling GG and GD. Adding GG and GD to DIU raises evaluated cost by \$1.043~billion, whereas adding them to DD+DG saves \$279~million. Investment falls by approximately \$1.532~billion in both comparisons, and generation costs rise by \$1.259 and \$1.252~billion, respectively. The reversal arises from the change in risk and recourse expenditure. Its increase falls from \$1.317~billion with both computing channels frozen to about \$1~million with both active. Even with DD frozen, adding DG to GG+GD reduces risk and recourse costs to nearly zero.

\subsection{Computational Performance}
\label{subsec:computation}

The eight core RTS-24 cases took 4--6 iterations and 118--373~s each. Across all 16 RTS-24 runs, the iteration range was unchanged and the longest run took 377~s. For IEEE 118-bus, all 16 runs used solver global bounds and complete separation. They took 10--21 iterations and 0.62--9.69~h each, with a maximum certified relative gap below $4.90\times10^{-5}$. A common-truth evaluation required 1680 dispatch LPs on RTS-24 and 5760 on IEEE 118-bus. Across the 32 factorial runs, every operating LP evaluated during separation was feasible, so no iteration required the infeasibility branch of Algorithm~\ref{alg:ccg}.

\begin{table}[!htb]
\centering
\caption{Vertices per stage--path pair by uncertainty budget $(\Gamma_G,\Gamma_N)$. Runtimes in seconds appear in parentheses.}
\label{tab:vertex_scalability}
\footnotesize
\setlength{\tabcolsep}{3pt}
\begin{tabular*}{\columnwidth}{@{\extracolsep{\fill}}cccc@{}}
\toprule
Selected DCs & $(1,1)$ & $(1,2)$ & $(2,2)$\\
\midrule
2 & 36 (58.6)   & 48 (44.1)   & 64 (47.9)\\
3 & 64 (122.5)  & 112 (140.6) & 196 (221.6)\\
4 & 100 (337.3) & 220 (389.8) & 484 (625.0)\\
\bottomrule
\end{tabular*}
\end{table}

All nine combinations of portfolio size and uncertainty budgets in Table~\ref{tab:vertex_scalability} passed the bound and separation checks. For each fixed RTS-24 plan (DIU and Full DDU), all 1680 dispatch LPs were feasible with native-load shedding prohibited. Lemma~\ref{lem:vertex_feasibility} thus certifies operating feasibility over $\mathcal U$ for both plans. For larger portfolios, a dualized MILP separation oracle could replace vertex enumeration given valid dual bounds and exact linearizations.

\subsection{Robustness to Economic and\texorpdfstring{\hfil\break}{ }Physical DDU Parameters}
\label{subsec:robustness}

\begin{figure}[!tb]
\centering
\includegraphics[width=\columnwidth]{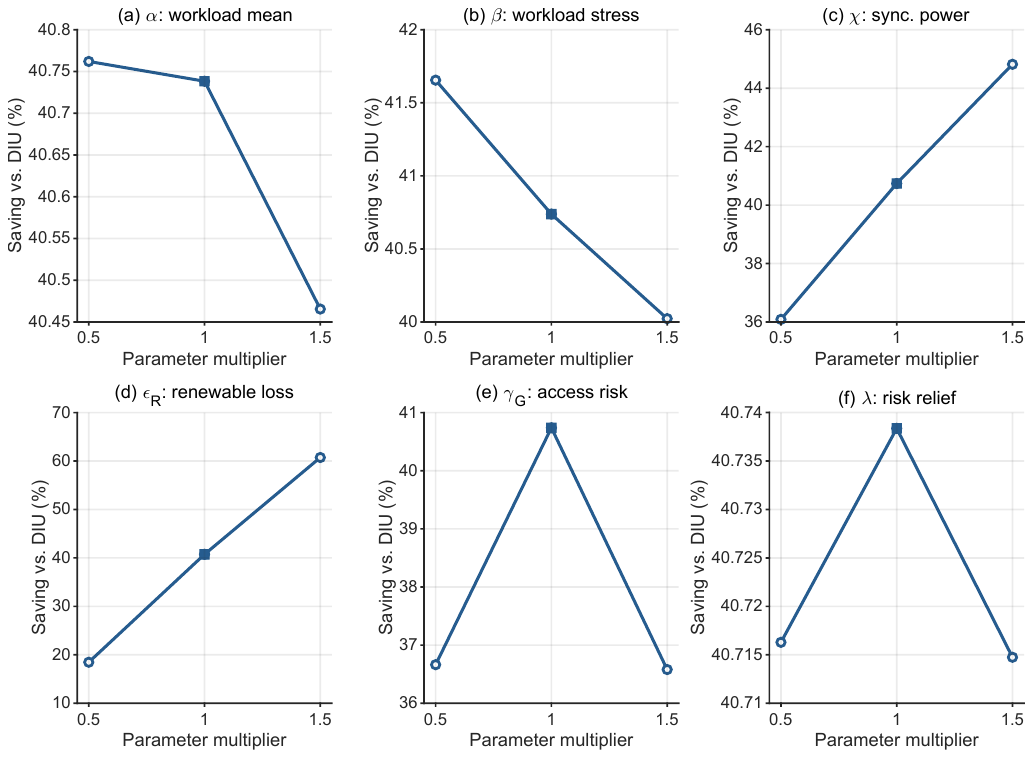}
\caption{RTS-24 cost savings relative to frozen DIU.}
\label{fig:individual_parameters}
\end{figure}

We reoptimize DIU and Full DDU for each tariff or physical parameter setting. All $1\times$ points in Fig.~\ref{fig:individual_parameters} use the same baseline pair as Table~\ref{tab:rts_main}. Scaling the investment-dependent terms by 0, 0.5, 1.0, and 1.5 yields savings of 0, 15.17, 40.74, and 62.90\%, respectively, with baseline demand stress and the access floor retained throughout. As the multiplier increases from 0.5 to 1.5, the overflow share rises from 0.19\% to 2.26\% under DIU but only from 0.07\% to 0.43\% under Full DDU, as terminal fast flexibility increases from 13.01 to 38.06~MW. The widening gap in high-priced cloud purchases helps explain the growing cost advantage. Halving all four penalties roughly halves the savings, yet Full DDU still uses 39.57\% less cloud service (Table~\ref{tab:tariff_sweep}). The access penalty has little effect because neither baseline plan violates its access limits.

\begin{table}[!htb]
\centering
\caption{RTS-24 recourse-tariff sensitivity under corresponding common DDU truth (\%).}
\label{tab:tariff_sweep}
\begin{tabular}{lrrrr}
\toprule
 & \multicolumn{2}{c}{\shortstack{Common-truth\\savings (\%)}} & \multicolumn{2}{c}{\shortstack{Cloud quantity\\reduction (\%)}}\\
\cmidrule(lr){2-3}\cmidrule(lr){4-5}
Scaled penalty & 0.5$\times$ & 1.5$\times$ & 0.5$\times$ & 1.5$\times$\\
\midrule
Shortfall & 40.00 & 41.47 & 51.07 & 51.08\\
Regular cloud & 32.21 & 37.03 & 46.19 & 46.65\\
Overflow cloud & 34.05 & 45.42 & 51.03 & 51.14\\
Connection violation & 40.74 & 40.74 & 51.07 & 51.07\\
All four penalties & 20.95 & 42.01 & 39.57 & 45.72\\
\bottomrule
\end{tabular}
\end{table}

Among the six coefficient groups varied individually in Fig.~\ref{fig:individual_parameters}, renewable-availability uncertainty has the largest effect on savings. Increasing the multiplier of $\epsilon_R$ from $0.5$ to $1.5$ raises savings from 18.46\% to 60.73\%. Scaling $\chi$ over the same range increases terminal fast flexibility from 13.16 to 39.37~MW. At access-risk multipliers of $0.5$, $1.0$, and $1.5$, Full-DDU cost remains near \$38.01~billion, while DIU cost varies from \$60.014 to \$64.142 and then to \$59.936~billion. Savings accordingly rise from 36.66\% to 40.74\% and then fall to 36.58\% (Fig.~\ref{fig:individual_parameters}(e)). The three plotted savings for reinforcement relief span less than 0.03~pp (Fig.~\ref{fig:individual_parameters}(f)).

\subsection{Sensitivity to Representative Operating Periods}
\label{subsec:temporal_sensitivity}

The four- and six-period profiles preserve annual hours, mean loads, and mean renewable availability while changing the coincidence of high demand and low renewable output. The most adverse six-period operating point pairs demand multipliers of 1.12 with a renewable capacity factor of 0.20. Full-DDU savings decline under both profiles but remain above 32\%, with similar terminal fast flexibility (Table~\ref{tab:temporal_resolution}).

\begin{table}[!htb]
\centering
\caption{RTS-24 sensitivity to temporal representation.}
\label{tab:temporal_resolution}
\begin{tabular}{rrrrr}
\toprule
Periods & DIU & Full DDU & Saving & Fast flex.\\
 & (B\$) & (B\$) & (\%) & (MW)\\
\midrule
2 & 64.142 & 38.011 & 40.74 & 26.30\\
4 & 62.217 & 40.441 & 35.00 & 26.16\\
6 & 68.684 & 46.661 & 32.06 & 28.82\\
\bottomrule
\end{tabular}
\end{table}

\subsection{Case Study Parameters and Numerical Settings}
\label{subsec:parameters}
\label{app:complete}

\subsubsection{Test Systems and Scenario Tree}
We use the MATPOWER cases \texttt{case24\_ieee\_rts} and \texttt{case118}. With $d=1/1.06$, an investment committed in stage $k$ has discount factor $d^{3(k-1)}$. Annual operating costs have weight $\delta_k=d^{3(k-1)}(1+d+d^2)$. The reference (R), high-demand (H), and efficiency (E) paths have probabilities 0.40, 0.35, and 0.25. All paths share the stage-1 decision. H branches at stage 2, and R and E separate at stage 3. The resulting tree has 12 distinct information nodes and 15 stage--path pairs.

\begin{table}[!htb]
\centering
\caption{Stage trajectories and cumulative energization fractions}
\label{tab:app_paths}
\footnotesize
\begin{tabular*}{\columnwidth}{@{\extracolsep{\fill}}lcrrrrr@{}}
\toprule
Quantity & Path & 1 & 2 & 3 & 4 & 5\\
\midrule
RTS-24 peak (kECU) & R & 185 & 380 & 580 & 790 & 1000\\
118-bus peak (kECU) & R & 300 & 650 & 1000 & 1400 & 1800\\
Computing load & H & 1 & 1.05 & 1.15 & 1.30 & 1.45\\
 & E & 1 & 1 & 1.03 & 1.07 & 1.12\\
Native load & R & 1 & 1.002 & 1.004 & 1.006 & 1.008\\
 & H & 1 & 1.010 & 1.020 & 1.030 & 1.040\\
 & E & 1 & 1.002 & 0.998 & 0.994 & 0.990\\
IT throughput & R & 1 & 1.08 & 1.16 & 1.24 & 1.32\\
 & H & 1 & 1.05 & 1.10 & 1.15 & 1.20\\
 & E & 1 & 1.08 & 1.28 & 1.50 & 1.72\\
Request limit & H & 1 & 0.85 & 0.68 & 0.52 & 0.45\\
 & E & 1 & 1 & 1.08 & 1.15 & 1.20\\
\midrule
Lag (stages) & & 0 & 1 & 2 & 3 & 4\\
\midrule
Energized fraction & R & 0 & 0.42 & 0.78 & 1 & 1\\
 & H & 0 & 0.24 & 0.50 & 0.82 & 1\\
 & E & 0 & 0.42 & 0.90 & 1 & 1\\
\bottomrule
\end{tabular*}
\end{table}

In Table~\ref{tab:app_paths}, computing-load multipliers scale each system's reference peak. Native-load multipliers scale the case-file bus demands. The computing-load and request-limit multipliers on R are one. The IT throughput in~\eqref{eq:compute_power} is 1.5~kECU per MW of IT power times the stage--path multiplier and the site factor $e_i$. A new request at site $i$ is bounded by its base rate $q_i$ times the request multiplier. Its energized fraction in~\eqref{eq:grid_access_state} is the tabulated lag fraction times the site speed $s_i$, capped at one. No request supplies power in its commitment stage. We therefore allow no new requests in stage~5, irrespective of the tabulated multipliers.

\subsubsection{Operating Profiles and Recourse Prices}
Each row of Table~\ref{tab:app_profiles} gives a simultaneous operating point. The two-period profile applies to both systems. The four- and six-period RTS-24 tests split the base periods into equal-duration blocks. Each profile represents 8760 hours and has means of 0.91 for native load, 0.875 for computing load, and 0.40 for renewable availability. The coincidence of high demand and low renewable output changes across profiles. Each test recomputes the stage-1 native peak used to set initial substation capacity.

\begin{table}[!htb]
\centering
\caption{Operating profiles for the base case and the RTS-24 temporal sensitivity tests}
\label{tab:app_profiles}
\footnotesize
\begin{tabular*}{\columnwidth}{@{\extracolsep{\fill}}ccrrrr@{}}
\toprule
Periods & $t$ & Hours & Native load & Computing $\psi_t$ & VRE $c^R_{mt}$\\
\midrule
2 & 1 & 4380 & 0.82 & 0.75 & 0.46\\
  & 2 & 4380 & 1.00 & 1.00 & 0.34\\
\midrule
4 & 1 & 2190 & 0.74 & 0.67 & 0.59\\
  & 2 & 2190 & 0.90 & 0.83 & 0.33\\
  & 3 & 2190 & 0.92 & 0.92 & 0.47\\
  & 4 & 2190 & 1.08 & 1.08 & 0.21\\
\midrule
6 & 1 & 1460 & 0.70 & 0.63 & 0.58\\
  & 2 & 1460 & 0.82 & 0.75 & 0.46\\
  & 3 & 1460 & 0.94 & 0.87 & 0.34\\
  & 4 & 1460 & 0.88 & 0.88 & 0.48\\
  & 5 & 1460 & 1.00 & 1.00 & 0.34\\
  & 6 & 1460 & 1.12 & 1.12 & 0.20\\
\bottomrule
\end{tabular*}
\end{table}

At each stage--path pair, genuine shortfall is capped at 0.5\% of hour-weighted computing demand and costs \$12{,}000 per kECU-hour. Cloud service costs \$25{,}000 per kECU-hour up to 6\% of demand and \$70{,}000 thereafter. Thus the incremental premium in~\eqref{eq:cloud_tariff} is \$45{,}000 per excess kECU-hour. An emergency access violation costs \$75{,}000/MWh. Native load must be served in full. Beginning in stage 2, renewable dispatch must cover at least 15\% of scheduled DC power in every period.

\subsubsection{Capacity Limits and Investment Costs}
Table~\ref{tab:ext_settings} summarizes the base cases. Initial computing capacity and access are available in stage 1. Subsequent computing, generation, renewable, fast-flexibility, line, and substation additions enter service one stage after commitment. Only projects that can enter service within the horizon are eligible. A line or substation project can be built in fractions up to one full project along each path.

\begin{table}[!htb]
\centering
\caption{System limits and base exposure coefficients}
\label{tab:ext_settings}
\footnotesize
\begin{tabular*}{\columnwidth}{@{\extracolsep{\fill}}lrr@{}}
\toprule
Parameter & RTS-24 & IEEE 118-bus\\
\midrule
Selected / candidate DC sites & 3 / 8 & 5 / 14\\
Renewable sites / line projects & 4 / 10 & 8 / 24\\
Initial computing limit (kECU/site) & 220 & 260\\
Initial access limit (MW/site) & 150 & 180\\
\midrule
\multicolumn{3}{@{}l}{Stage build limit / total limit per site or generator}\\
Computing (kECU) & 320 / 680 & 360 / 850\\
Conventional additions (MW) & 100 / 250 & 130 / 320\\
Renewables (MW) & 150 / 600 & 220 / 900\\
Fast flexibility (MW) & 50 / 150 & 70 / 220\\
\midrule
Initial substation headroom (MW) & 55 & 65\\
Substation upgrade (MW) & 240 & 320\\
Full upgrade cost (million USD) & 65 & 82\\
\midrule
Workload attraction $\alpha_0$ & 0.075 & 0.070\\
Workload stress $\beta_0$ & 0.030 & 0.028\\
Power deviation $\chi$ & 0.055 & 0.050\\
Renewable loss $\epsilon_R$ & 0.300 & 0.300\\
Access exposure $\gamma_0^G$ & 0.060 & 0.055\\
Substation relief $\lambda^H$ & 0.085 & 0.080\\
Line relief scale $\lambda^F_0$ & 0.060 & 0.055\\
\bottomrule
\end{tabular*}
\end{table}

At candidate buses, initial substation capacity equals peak stage-1 native demand plus the headroom in Table~\ref{tab:ext_settings}. At other buses, the corresponding headroom is 10{,}000~MW. The reference angle is zero, and all bus angles lie in $[-\pi,\pi]$ radians. We limit substation loading and branch flows to 90\% of their respective capacities after reinforcement. For a branch rated at $F$~MW, a full project adds $\Delta F=\min\{170,\max\{70,0.5F\}\}$~MW and costs $16+0.15\Delta F$ million USD. We use 250 and 300~MW for missing or nonpositive branch ratings on RTS-24 and IEEE 118-bus, respectively. The full projects in the two cases add 170 and 150~MW at a cost of 41.5 and 38.5 million USD, respectively. The candidate projects are branches 14--23 on RTS-24 and branches 12--15, 17, 20, 23, 24, 27, 28, 32, 38, 41--43, 47, 48, 50--53, and 65--67 on IEEE 118-bus, in case-file order.

Renewables and fast flexibility cost 0.65 and 0.95 million USD/MW, respectively. Renewable operation costs \$1.50/MWh. The RTS-24 renewable buses are 17, 18, 19, and 9. The IEEE 118-bus renewable buses are 100, 59, 77, 92, 17, 54, 56, and 69. For conventional generation, we use the marginal cost at the midpoint of the original output range for polynomial costs and the end-to-end slope for piecewise linear costs. We relax minimum output to zero for dispatch. Conventional additions cost $1.25+0.45\,\widehat c_g$ million USD/MW, where $\widehat c_g$ is the operating cost coefficient after min--max normalization over generators.

\subsubsection{Site-Specific Inputs}
Table~\ref{tab:app_sites} gives the RTS-24 inputs. The cost columns $f_i$, $c_i$, and $a_i$ give the fixed site cost, computing cost per kECU, and access cost per MW in millions of USD. Initial and subsequent capacity purchases have the same unit costs. For buses 11 and 12, the unrounded request limit is $150+130(7/22)$~MW. The three raw weights $u_i$, $v_i$, and $w_i$ apply to mean workload, workload stress, and access exposure, respectively.

\begin{table}[!htb]
\centering
\caption{RTS-24 candidate sites in model order}
\label{tab:app_sites}
\footnotesize
\setlength{\tabcolsep}{2.3pt}
\begin{tabular*}{\columnwidth}{@{\extracolsep{\fill}}rrrrrrrr@{}}
\toprule
Bus & PUE & $e_i$ & $q_i$ (MW) & $s_i$ & $f_i$ & $c_i$ & $a_i$\\
\midrule
21 & 1.10 & 1.00 & 280.00 & 1.16 & 49 & 18.70 & 0.31\\
15 & 1.07 & 1.07 & 215.00 & 1.04 & 16 & 17.05 & 0.30\\
16 & 1.13 & 0.97 & 215.00 & 0.72 & 23 & 17.55 & 0.42\\
20 & 1.08 & 1.04 & 215.00 & 1.00 & 32 & 18.00 & 0.33\\
23 & 1.07 & 1.06 & 215.00 & 1.12 & 50 & 18.80 & 0.31\\
11 & 1.14 & 0.95 & 191.36 & 0.68 & 25 & 17.65 & 0.46\\
12 & 1.10 & 1.00 & 191.36 & 0.92 & 34 & 18.00 & 0.36\\
13 & 1.10 & 1.02 & 150.00 & 0.82 & 21 & 17.30 & 0.40\\
\bottomrule
\end{tabular*}
\smallskip

\begin{tabular*}{\columnwidth}{@{\extracolsep{\fill}}rrrrrrrrr@{}}
\toprule
Bus & 21 & 15 & 16 & 20 & 23 & 11 & 12 & 13\\
\midrule
$u_i$ & 0.88 & 1.10 & 1.12 & 0.82 & 0.78 & 1.22 & 0.90 & 1.18\\
$v_i$ & 0.78 & 2.60 & 1.15 & 0.76 & 0.68 & 1.22 & 0.80 & 1.05\\
$w_i$ & 0.78 & 2.05 & 1.12 & 0.82 & 0.70 & 1.22 & 0.82 & 1.12\\
\bottomrule
\end{tabular*}
\end{table}

On both systems, $S_i$ denotes grid strength min--max normalized over candidate sites. We measure strength by the sum of incident in-service branch ratings plus 50~MW per incident branch, using 250~MW for any nonpositive rating in this screening step.

On the IEEE 118-bus system, the DC candidates in order are 49, 80, 89, 12, 32, 37, 105, 61, 26, 74, 18, 72, 101, and 21. All have $\mathrm{PUE}=1.10$ and $e_i=1$. Let $U_i$ denote local native demand min--max normalized over these sites. The IEEE 118-bus inputs are
\begin{equation*}
\begin{aligned}
f_i&=32+16U_i+6S_i, & c_i&=18+0.7U_i+0.4S_i,\\
a_i&=0.24+0.42(1-S_i), & q_i&=180+160S_i,\\
s_i&=0.70+0.42S_i. &&
\end{aligned}
\end{equation*}
With $\bar U$ the candidate mean, the three raw weights are
\begin{equation*}
\begin{aligned}
u_i&=\min\{1.6,\max\{0.4,1+0.75(U_i-\bar U)\}\},\\
v_i&=0.60+1.10[0.45U_i+0.55(1-S_i)],\\
w_i&=0.60+1.15[0.30U_i+0.70(1-S_i)].
\end{aligned}
\end{equation*}

\subsubsection{Exposure and Frozen Reference Maps}
For both networks, we divide each raw weight by its candidate mean and denote the normalized values by $\tilde u_i$, $\tilde v_i$, and $\tilde w_i$. For DD, $\alpha_i=\alpha_0\tilde u_i$, $\beta_i=\beta_0\tilde v_i$, and $\sigma^0_{kst}=0.03D^0_{kst}$. The maturation lag is one stage and $\rho_D=0.60$. Thus 40\% of a newly commissioned increment contributes to the workload driver one stage later. For DG, $\underline\chi_i=0.25\chi_i$ limits the maximum offset to 75\% of the gross synchronized deviation. For GG, the maximum loss is 30\% of the renewable output available before stress.

For GD, let $\widehat s_i$ be min--max normalized site speed and set $h_i=1-(S_i+\widehat s_i)/2$ on both systems. Write $\bar h$ for its candidate mean and $b=\max_j|h_j-\bar h|$. Both cases have $b>0$. We compute the risk multiplier and the active exposure coefficient as
\begin{equation*}
\begin{aligned}
r_i&=\min\{1.65,\max\{0.55,1+0.65(h_i-\bar h)/b\}\},\\
\gamma_i^G&=\gamma_0^G r_i\tilde w_i.
\end{aligned}
\end{equation*}
We compute benchmark access $G^{\mathrm{ref}}_{iks}$ from~\eqref{eq:grid_access_state} using the initial access limit and 70\% of each admissible request limit. The floor is $\underline\sigma^G_{iks}=0.025r_iG^{\mathrm{ref}}_{iks}$. For line relief, we multiply $\lambda^F_0$ by the absolute power transfer distribution factor for an injection at site $i$ and withdrawal at the reference bus, divided by the largest such absolute factor among candidate lines. A zero maximum gives zero relief.

The nominal plan at $\xi=0$ selects buses 21, 23, and 12 on RTS-24 and 89, 37, 61, 26, and 72 on IEEE 118-bus. It supplies the reference mature capacity, facility power, and renewable capacities for the frozen DD, DG, and GG maps in Section~\ref{subsec:primitive_frozen}. For frozen GD, let $L^0_{iks}$ be the right-hand side of~\eqref{eq:gd_relief_network} evaluated at the nominal reinforcements. With $\gamma_i^{0}=\gamma_0^G r_i[1+0.25(\tilde w_i-1)]$, the frozen loss amplitude is
\begin{equation*}
z_i\left[\underline\sigma^G_{iks}+\max\{0,\gamma_i^{0}G^{\mathrm{ref}}_{iks}-L^0_{iks}\}\right].
\end{equation*}
This construction keeps the benchmark requests fixed as the planning model changes. In the common evaluation, the four active maps use each plan's own investments.

\subsubsection{Evaluation and Solver Settings}
\label{subsec:protocol}
Service volumes sum one representative year per stage. Operating costs include all three discounted years. For Fig.~\ref{fig:rts_exposure}, we measure DD and GG in the final operating period and sum GG losses over renewable sites. On each path, DG is the sum of the two largest power-deviation amplitudes and GD is the largest access-loss amplitude among selected sites. We then average each measure over paths using the scenario probabilities.

The implementation uses MATLAB, YALMIP, and Gurobi. The factorial runs allow 50 master iterations, with a relative MIP gap of $2\times10^{-5}$ and master time limits of 1800~s and 3600~s on RTS-24 and IEEE 118-bus, respectively. Each node starts with $\xi^D=\xi^R=1$ and all local stresses set to zero. We add an optimality block if the discounted cost violation before scenario weighting exceeds \$1{,}000, equivalent to a stage-specific tolerance of $1000/\delta_k$ USD in~\eqref{eq:violated_vertex}. The exact convergence result in Section~\ref{sec:solution} assumes zero cut tolerance.

The relative and absolute stopping thresholds are $5\times10^{-5}$ and \$50{,}000, respectively. On RTS-24, convergence is monitored using the difference between the best robust-feasible objective and the restricted master incumbent objective. The algorithm also terminates when no new recourse block is generated. On IEEE 118-bus, the solver-reported global lower bound of the restricted master is used to compute the certified relative gap in~\eqref{eq:gap}.

For $(\Gamma_G,\Gamma_N)=(1,2)$, the number of stress vertices in~\eqref{eq:vertex_count} reduces to
\begin{equation*}
N_V=4(1+n_s)\left[1+n_s+\binom{n_s}{2}\right].
\end{equation*}
With $n_s=3$ or 5 selected sites, the counts are 112 and 384. Multiplying by 15 stage--path pairs gives 1680 and 5760 dispatch LPs per fixed plan, respectively.

\subsection{Complete Factorial Results}
\label{app:factorial}
\label{subsec:factorial}
Table~\ref{tab:all32} reports all $2^4$ planning models on each network. The active set $S$ identifies which channels respond to investment during planning. We evaluate every resulting policy under all four channels. The saving in percent is $100[J(\varnothing)-J(S)]/J(\varnothing)$, with $J(\varnothing)$ the evaluated cost of frozen DIU on the same network. All percentages and contrasts use unrounded costs.

\begin{table*}[!t]
\centering
\caption{Full factorial results under the common four-channel evaluation. Costs are in billion USD. Risk share is the penalty share in Table~\ref{tab:rts_main}. It includes all risk and recourse costs. Cloud service includes overflow.}
\label{tab:all32}
\label{tab:app_rts_costs}
\footnotesize
\setlength{\tabcolsep}{1.8pt}
\begin{tabular*}{\textwidth}{@{\extracolsep{\fill}}l*{12}{r}@{}}
\toprule
& \multicolumn{10}{c}{RTS-24} & \multicolumn{2}{c@{}}{IEEE 118-bus}\\
\cmidrule(lr){2-11}\cmidrule(l){12-13}
& \multicolumn{4}{c}{Discounted cost} & Saving & Risk share & \multicolumn{3}{c}{Share of demand (\%)} & Fast flex. & Cost & Saving\\
\cmidrule(lr){2-5}\cmidrule(lr){8-10}
Active set $S$ & Investment & Generation & Risk/recourse & $J(S)$ & (\%) & (\%) & Shortfall & Cloud & Overflow & (MW) & $J(S)$ & (\%)\\
\midrule
DIU & 19.677 & 2.647 & 41.818 & 64.14158 & $0.000$ & 65.20 & 0.392 & 2.422 & 0.876 & 0.00 & 50.71353 & $0.000$\\
\midrule
DD & 19.589 & 2.678 & 37.026 & 59.29255 & $7.560$ & 62.45 & 0.395 & 2.163 & 0.864 & 0.00 & 51.11563 & $-0.793$\\
DG & 19.674 & 2.631 & 31.236 & 53.53994 & $16.528$ & 58.34 & 0.140 & 1.975 & 0.718 & 25.84 & 47.93193 & $5.485$\\
GG & 19.688 & 2.646 & 28.340 & 50.67478 & $20.995$ & 55.93 & 0.369 & 1.707 & 0.483 & 0.00 & 50.86503 & $-0.299$\\
GD & 19.669 & 2.647 & 41.884 & 64.19956 & $-0.090$ & 65.24 & 0.392 & 2.426 & 0.876 & 0.00 & 49.76036 & $1.880$\\
\midrule
DD+DG & 19.579 & 2.683 & 30.959 & 53.22072 & $17.026$ & 58.17 & 0.140 & 1.966 & 0.709 & 26.31 & 47.72665 & $5.890$\\
DD+GG & 19.593 & 2.687 & 23.605 & 45.88618 & $28.461$ & 51.44 & 0.375 & 1.449 & 0.469 & 0.00 & 50.90197 & $-0.372$\\
DD+GD & 19.572 & 2.691 & 36.959 & 59.22171 & $7.670$ & 62.41 & 0.389 & 2.160 & 0.864 & 0.00 & 51.13190 & $-0.825$\\
DG+GG & 19.685 & 2.631 & 16.015 & 38.33151 & $40.239$ & 41.78 & 0.078 & 1.201 & 0.262 & 25.84 & 47.68700 & $5.968$\\
DG+GD & 19.666 & 2.630 & 31.248 & 53.54359 & $16.523$ & 58.36 & 0.140 & 1.976 & 0.719 & 25.84 & 47.89643 & $5.555$\\
GG+GD & 19.680 & 2.646 & 28.407 & 50.73260 & $20.905$ & 55.99 & 0.370 & 1.711 & 0.483 & 0.00 & 51.75659 & $-2.057$\\
\midrule
DD+DG+GG & 19.594 & 2.681 & 15.743 & 38.01785 & $40.728$ & 41.41 & 0.078 & 1.191 & 0.252 & 26.30 & 47.48063 & $6.375$\\
DD+DG+GD & 19.570 & 2.681 & 30.971 & 53.22189 & $17.024$ & 58.19 & 0.140 & 1.967 & 0.709 & 26.31 & 47.69269 & $5.957$\\
DD+GG+GD & 19.579 & 2.696 & 23.532 & 45.80750 & $28.584$ & 51.37 & 0.370 & 1.446 & 0.469 & 0.00 & 50.86336 & $-0.295$\\
DG+GG+GD & 19.678 & 2.631 & 16.027 & 38.33513 & $40.234$ & 41.81 & 0.078 & 1.202 & 0.262 & 25.84 & 47.65158 & $6.038$\\
\midrule
Full & 19.587 & 2.677 & 15.747 & 38.01134 & $40.738$ & 41.43 & 0.078 & 1.191 & 0.252 & 26.30 & 47.44814 & $6.439$\\
\bottomrule
\end{tabular*}
\end{table*}

Full DDU attains the lowest evaluated cost on both networks. Relative to frozen DIU, it saves 40.74\% on RTS-24 and 6.44\% on IEEE 118-bus. The strongest individual channel differs between the networks. On RTS-24, GG alone saves 21.00\%. On IEEE 118-bus, DG alone saves 5.48\%, while GG alone raises cost by 0.30\%.

On RTS-24, adding DG to GG reduces total cost by \$12.343~billion. Lower risk and recourse costs account for \$12.325~billion of this reduction. Investment falls by only \$2.83~million.

\emph{Shapley attribution.} For each channel $i$, the other three channels form eight possible predecessor sets. In~\eqref{eq:shapley}, the empty and three-channel sets each receive weight $1/4$, and the six one- or two-channel sets each receive weight $1/12$. We apply these weights to $J(S)-J(S\cup\{i\})$ and scale the weighted sum by $100/J(\varnothing)$ to express it in percentage points.

\emph{Cross-group interaction.} Let $C=\{DD,DG\}$ and $G=\{GG,GD\}$. With both computing channels frozen, recognizing the two grid risks saves $J(\varnothing)-J(G)$. With both computing channels active, it saves $J(C)-J(\mathcal N)$. Subtracting the first saving from the second gives $I_{\mathrm{Cross}}$ in~\eqref{eq:interactions}.

On RTS-24, the two savings are \$13.4090 and \$15.2094~billion. Their difference of \$1.8004~billion equals 2.81\% of the DIU cost. On IEEE 118-bus, the savings change sign, from $-\$1.0431$ to $+\$0.2785$~billion. Their difference is \$1.3216~billion, or 2.61\% of the DIU cost. Thus screening the grid channels with computing exposures frozen would reject a change that lowers cost once computing exposures respond to investment.

\begin{samepage}
\section{Conclusion}
\label{sec:conclusion}

We developed a multi-stage DC--grid co-expansion framework that jointly captures investment-induced uncertainty and its mitigation. By evaluating expansion policies under common decision-dependent physical mappings, we quantified how interactions among four DDU channels influence the economic value of infrastructure investments.
\end{samepage}

Jointly modeling the four channels reduced total discounted costs by 40.74\% on IEEE RTS-24 and 6.44\% on the IEEE 118-bus system relative to frozen DIU. On the two systems, the joint saving exceeded the sum of the separate computing- and grid-side savings by 2.81 and 2.61 percentage points, respectively. The interaction between workload feedback and synchronized power deviations changed from substitution to complementarity. Screening risks one at a time would therefore miss investments whose value depends on anticipating both types of exposure.

The results highlight the importance of coordinating computing deployment with grid energization and network reinforcement. Fast flexibility reduces exposure to synchronized power deviations, while adequate hosting capacity remains essential for sustained local computing-service delivery. Planners should therefore distinguish between temporary power fluctuations and structural capacity constraints when allocating mitigation investments. Future work will extend the proposed framework to decentralized co-expansion with multiple DC developers and quantify how limited information sharing affects investment decisions and system-wide costs.

\bibliographystyle{IEEEtran}
\bibliography{main}
\end{document}